\documentclass[aps,prd,preprintnumbers,showpacs,showkeys,nofootinbib,
superscriptaddress,fleqn,floatfix,tightenlines,10pt,
byrevtex]{revtex4-2}
\usepackage{amsmath,amsfonts,amssymb,amscd,amsxtra,amsthm}
\usepackage{graphicx}  
\usepackage{epstopdf}
\usepackage{dcolumn}  
\usepackage{bm}          
\usepackage{slashed}
\usepackage{cancel}
\usepackage{mathtools}
\usepackage{amsbsy}
\usepackage{amstext}

\usepackage[utf8]{inputenc}
\usepackage[normalem]{ulem}
\usepackage[dvipsnames]{xcolor}
\usepackage{tabularx}
\usepackage{enumitem}
\usepackage{array}
\usepackage{tikz}
\usepackage{pgfplots}
\pgfplotsset{compat=1.18}  
\usepackage{multirow}
\usepackage{physics}
\usepackage{hyperref}
\usepackage{cleveref}
\usepackage{booktabs}
\renewcommand{\det}{\mathrm{det}}
\newcommand{\Det}{\mathrm{Det}}

\makeatletter
\newcommand{\rev@soutm}[2]{\text{\sout{$\m@th#1#2$}}}
\newcommand{\revdel}[1]{{\color{blue}\ifmmode\mathpalette\rev@soutm{#1}\else\sout{#1}\fi}}
\makeatother

\begin{document}
\preprint{INHA-NTG-14/2026}
\title{Heavy-light quark interactions and the chromomagnetic operator
  in the QCD instanton vacuum}

\author{N. Rakhimov}
\email{n.r.rakhimov@gmail.com}
\affiliation{Institute of Quantum Science, Inha University, Incheon 22212,
  Republic of Korea}

\author{Ki-Hoon~Hong}
\email{kihoon.hong@inha.ac.kr}
\affiliation{Institute of Quantum Science, Inha University, Incheon
  22212, Republic of Korea}
\affiliation{Quantum AI Innovative Technology Institute (Q-AIT), Hoseo
  University, Asan 31499, Republic of Korea}

\author{Hyun-Chul~Kim}
\email{hchkim@inha.ac.kr}
\affiliation{Department of Physics, Inha University, Incheon 22212,
  Republic of Korea}
\affiliation{Institute of Quantum Science, Inha University, Incheon
  22212, Republic of Korea}
\affiliation{School of Physics, Korea Institute for Advanced Study
  (KIAS), Seoul 02455, Republic of Korea} 

\author{M.~M. Musakhanov}
\email{musakhanov@gmail.com}
\affiliation{Institute of Theoretical Physics, National University of
  Uzbekistan, Tashkent 100174, Uzbekistan}

\begin{abstract}
We investigate the interaction between a static heavy quark and $N_f$
massless light flavors in the QCD instanton vacuum at leading order
in $1/N_c$. The average over the color orientations of the instantons
yields a nonlocal heavy--light interaction, the strength of which is
fixed by the dynamical quark mass and the form factor of the zero
modes. In terms of the dynamical quark fields, we derive the
effective chiral action, which is invariant under the chiral
$\mathrm{SU}(N_f)_L\times\mathrm{SU}(N_f)_R$ transformation and
respects heavy-quark spin symmetry. The heavy--light interaction from
the instanton vacuum, however, does not produce an isolated heavy--light
state. We also construct the effective operators for the quark--gluon
mixed operators, in which a functional of the gluon field is placed
between the heavy-quark fields, and apply them to the chromomagnetic
operator. The instanton contribution to the chromomagnetic parameter
$\lambda_2$ is determined from Euclidean correlation functions of the
heavy-meson current, which require no bound state. We obtain  
$\lambda_2^{\mathrm{inst}} = 0.0161~\mathrm{GeV}^2$. The instanton
effects thus contribute to the empirical value of $\lambda_2$ by about
$13\%$.  
\end{abstract}

\maketitle
\section{Introduction}
\label{sec:1}
Heavy-quark effective theory (HQET) describes the interaction of a
heavy quark with gluons whose momenta are of order
$\Lambda_{\mathrm{QCD}}$, much smaller than the heavy-quark mass
$m_Q$~\cite{Isgur:1989vq, Isgur:1990yhj, Eichten:1989zv,
  Georgi:1990um}. The effective Lagrangian is expanded in powers of
$1/m_Q$, and only its leading term remains in the infinitely heavy
quark mass limit, $m_Q\to\infty$~\cite{Neubert:1993mb}. In this limit
the velocity of the heavy quark is not changed by the
interaction~\cite{Georgi:1990um}, so that the heavy quark acts as a
static color source in the rest frame of the hadron. The heavy-quark
spin $\mathbf{J}_Q$ couples to the gluon field only through the
chromomagnetic moment, which is proportional to
$1/m_Q$~\cite{Eichten:1990vp, Falk:1990pz}. Consequently,
$\mathbf{J}_Q$ decouples from the gluon field in this limit and is
conserved. Because the spin $\mathbf{J}$ of the heavy hadron is
conserved, the total angular momentum of the light degrees of
freedom, $\mathbf{j}\equiv\mathbf{J}-\mathbf{J}_Q$, is also
conserved.
Heavy-quark spin symmetry (HQSS) thus emerges in the limit
$m_Q\to\infty$~\cite{Isgur:1989vq, Isgur:1990yhj}. Since the spin of a
heavy hadron takes the values $J=j\pm1/2$, the heavy mesons with
$j=1/2$ form a degenerate doublet with spin 0 and 1. The mesons with
$j^P=1/2^-$ and $j^P=1/2^+$ constitute the negative-parity doublet
$(0^-,1^-)$ and the positive-parity doublet $(0^+,1^+)$,
respectively~\cite{Nowak:1992um}. Each member of these doublets
consists of a heavy quark and a light antiquark $\bar q$ with
$q=u,d,s$, so that it belongs to the antitriplet
$\bar{\mathbf{3}}$ of the flavor $\mathrm{SU}(3)$ symmetry of the
light quarks~\cite{Wise:1992hn,
  Burdman:1992gh, Yan:1992gz, Casalbuoni:1996pg}.

In addition to the spin symmetry, the limit $m_Q\to\infty$ implies
heavy-quark flavor symmetry, because the interaction of a static
color source does not depend on $m_Q$~\cite{Shuryak:1981fza,
  Nussinov:1986hw, Voloshin:1986dir, Isgur:1989vq, Isgur:1990yhj}.
The two symmetries are combined into the heavy-quark spin-flavor
symmetry $\mathrm{SU}(2N_h)$ for $N_h$ heavy flavors, under which the
interaction in this limit is invariant. The structure of a heavy
hadron is therefore governed by the light degrees of freedom
surrounding the static color source~\cite{Neubert:1993mb,
  Casalbuoni:1996pg, Bigi:1997fj, Manohar:2000dt, Grozin:2004yc}. For
a finite heavy-quark mass, both symmetries are broken by corrections
of order $1/m_Q$, which HQET expresses in terms of local
operators~\cite{Eichten:1990vp, Luke:1990eg, Falk:1990pz,
  Mannel:1991mc}. Although HQET provides a systematic framework that
reduces the hadronic matrix elements of these operators to a small
number of universal parameters, the parameters themselves arise from
the dynamics of nonperturbative QCD. This dynamics is therefore
indispensable for a quantitative description of heavy hadrons.

At order $1/m_Q$, the operators in the effective Lagrangian are the
kinetic and chromomagnetic operators~\cite{Falk:1992wt,
  Neubert:1993mb}. Additional quark--gluon mixed operators arise at
the same order in the QCD matching of heavy--heavy and heavy--light
currents. The kinetic operator represents the kinetic energy of the
heavy quark inside the hadron and breaks only the flavor symmetry. The
chromomagnetic operator couples the heavy-quark spin to the
chromomagnetic field, so that it breaks the spin symmetry as well and
removes the degeneracy of each doublet. The resulting corrections to
the heavy-meson masses are expressed in terms of two parameters,
$\lambda_1$ and $\lambda_2$, which are defined as the forward matrix
elements of the kinetic and chromomagnetic operators in a heavy meson,
respectively. The $B^*$--$B$ mass splitting yields
$\lambda_2\simeq0.12~\mathrm{GeV}^2$. Both parameters were determined
from QCD sum rules~\cite{Ball:1993xv, Neubert:1996wm} and in lattice
QCD~\cite{Gimenez:1996av, Kronfeld:2000gk, Gambino:2017vkx}.

Although these methods yield the values of the parameters, a
microscopic description of the QCD vacuum is required to understand
how the gluon field gives rise to the interaction between a heavy
quark and the light degrees of freedom. The instanton vacuum provides
such a description. The QCD vacuum is approximated by a dilute
ensemble of instantons and antiinstantons. Their average size
$\rho$ and average separation $R$ were first estimated
phenomenologically~\cite{Shuryak:1981ff}, were then derived 
from a variational principle~\cite{Diakonov:1983hh}, and are
supported by lattice QCD simulations~\cite{Chu:1994vi, Negele:1998ev,
DeGrand:2001tm, Faccioli:2003qz}. Throughout this work, we use the
phenomenological values $\rho=1/3$~fm and
$R=1$~fm~\cite{Shuryak:1981ff}. The fermionic zero modes of the
instantons generate spontaneous chiral symmetry breaking and a
momentum-dependent dynamical quark mass, which results in an
effective low-energy theory of light quarks~\cite{Diakonov:1985eg,
Diakonov:1995ea, Schafer:1996wv, Diakonov:2002fq}.

A static heavy quark is represented by a Wilson line along the time
direction~\cite{Wilson:1974sk, Eichten:1989zv}. The effects of
instantons on the forces between heavy quarks, including the
spin-dependent ones, were examined in early studies on the basis of
the Wilson loop~\cite{Wilczek:1977md, Callan:1978ye, Eichten:1980mw}.
In the instanton vacuum, the average of the Wilson line over the
ensemble yields a shift of the heavy-quark mass, and the
corresponding average of the Wilson loop gives the central part of
the heavy-quark potential~\cite{Diakonov:1989un}. The spin-dependent
part was derived from this central potential, and the complete
potential was applied to the mass spectra and the electromagnetic
transitions of the charmonia~\cite{Yakhshiev:2016keh,
  Yakhshiev:2018juj, Hong:2022sht}. Perturbative gluon corrections to
the heavy-quark correlators in the instanton background were
evaluated in Ref.~\cite{Musakhanov:2020hvk}. Nonperturbative
spin-dependent forces were reexamined with a denser instanton
ensemble in Ref.~\cite{Shuryak:2021fsu}.

Heavy--light mesons were studied in the random instanton vacuum by
means of the light-quark propagator~\cite{Shuryak:1992jz}. The
heavy-meson correlator was then evaluated in a random and dilute gas
of instantons in the planar approximation at leading order in
$1/m_Q$~\cite{Chernyshev:1994zm}. The instanton-induced interactions
between heavy and light quarks were subsequently derived together
with the recoil and chromomagnetic corrections of order
$1/m_Q$~\cite{Chernyshev:1995gj}. On the other hand, the low-energy
QCD partition function was derived from the instanton vacuum by
expressing the light-quark determinant in terms of the zero modes and
averaging it over the instanton ensemble~\cite{Diakonov:1985eg,
  Diakonov:1995ea}. The dynamical quark mass is then determined
self-consistently by the saddle-point equation instead of at leading
order in the instanton density. When this determinant is included in
the heavy-quark propagator, the resulting interactions between heavy
and light quarks are determined by $\rho$ and $R$
alone~\cite{Musakhanov:2017gym}. This formalism was
employed to derive the effective heavy--light interaction for a single
light flavor, $N_f=1$, from which a heavy-meson effective Lagrangian
was constructed and the masses and weak decay constants of the $D$ and
$B$ mesons were computed~\cite{Hong:2024ptu}. The description of
pseudoscalar heavy mesons was then extended beyond the static limit
by including finite-mass effects in the heavy--light
loop~\cite{Hong:2026snd}.

In the present work, we concentrate on the formalism and extend these
studies in two directions. First, we derive the heavy--light
interaction for an arbitrary number $N_f$ of massless light flavors
at leading order in $1/N_c$. The average over the color orientations
of the instantons yields a nonlocal interaction, in which the heavy
quark couples to the 't~Hooft determinant of the light
flavors~\cite{tHooft:1976snw} and to its cofactors. The strength of
this interaction is fixed by the dynamical quark mass and the form
factor of the zero modes, so that the heavy--light sector contains no
adjustable parameter. The interaction is invariant under the chiral
$\mathrm{SU}(N_f)_L\times \mathrm{SU}(N_f)_R$ transformation. For a static heavy quark,
it also respects HQSS, so that the members of each doublet remain
degenerate. The light-quark sector beyond the chiral
limit was treated in Refs.~\cite{Musakhanov:1998wp, Kim:2005jc,
  Goeke:2007bj}.

Second, we consider the quark--gluon mixed operators
$\bar h\,\Gamma\,\mathcal{F}[A]\,h$, in which a functional
$\mathcal{F}[A]$ of the gluon field is placed between the heavy-quark
fields. The chromomagnetic operator belongs to this class. For gluon
operators and mixed operators of light quarks, effective operators
were constructed in the instanton vacuum by replacing the gluon field
with that of a single instanton, which couples to the light quarks
through the zero modes~\cite{Diakonov:1995qy, Polyakov:1996kh,
  Balla:1997hf, Kim:2023pll}. We apply this method to the operators
with heavy-quark fields, for which the same instanton acts on the
heavy quark through the Wilson line. Although the instanton vacuum
does not confine quarks~\cite{Callan:1977gz, Callan:1978ye,
  Diakonov:1989un, Brower:1998ep}, the instanton-induced chiral
force among light quarks is strong enough to bind the low-lying
mesons~\cite{Diakonov:1985eg, Goeke:2007bj, Nam:2007gf, Shim:2017wcq,
  Shim:2018rwv} and baryons~\cite{Diakonov:1987ty, Christov:1995vm,
  Choi:2025nshb, Lee:2026emff}. However, the heavy--light interaction
does not produce an isolated heavy--light state.
Instead of computing the masses of heavy mesons, we therefore
evaluate the instanton contribution to $\lambda_2$, which determines
the mass splitting between the two members of the doublet
$(0^-,1^-)$. 

The paper is organized as follows. In Sec.~\ref{sec:2}, we derive the
interaction of a static heavy quark with $N_f$ light flavors from the
instanton vacuum. In Sec.~\ref{sec:3}, we rewrite it in the dynamical
quark basis and obtain the effective chiral action with heavy-quark
spin symmetry. The effective operators are constructed in
Sec.~\ref{sec:4} and are applied to the chromomagnetic operator in
Sec.~\ref{sec:5}. Section~\ref{sec:6} summarizes the present work.
The color-orientation average for $N_f=2$, the Wilson line in the
field of a single instanton, and the partial-wave form of the
correlation functions are presented in Appendices~\ref{app:1},
\ref{app:2}, and \ref{app:3}, respectively. 

\section{Heavy--light quark interaction from the instanton vacuum}
\label{sec:2}
We start from the gluon field of the instanton vacuum, which is
approximated in the dilute liquid picture by a superposition of
$N_+$ instantons and $N_-$ antiinstantons~\cite{Shuryak:1981ff,
  Diakonov:1983hh, Diakonov:1985eg}:
\begin{align}
\label{eq:1}
A_\mu(x) = \sum_{I=1}^{N_+}A_{I\,\mu}(x) + \sum_{\bar I=1}^{N_-}
  A_{\bar I\,\mu}(x),
\end{align}
where each of them is characterized by its collective coordinates
$\xi_I=(z_I,U_I)$, namely its position $z_I$ and its color
orientation $U_I$, and is taken to have the average size $\rho$. The
$N_f$ massless light flavors are treated in the zero-mode
approximation~\cite{Diakonov:1985eg}, in which the quark propagator
in the field of each instanton or antiinstanton reduces to the sum of
the free propagator and the contribution of the fermionic zero mode.
The fermion determinant is split at the Pauli--Villars mass
$M_1\sim1/\rho$ into high-frequency and low-frequency parts, the
latter of which is evaluated in this approximation and is normalized
by $M_1$. Averaged over the collective coordinates, this part is
given in Euclidean space by~\cite{Diakonov:1995ea, Diakonov:1995qy}
\begin{align}
\label{eq:2}
\overline{\Det}_{N_\pm}
=(iM_1)^{-N_f(N_++N_-)}\int D\psi^\dagger D\psi\,
\exp\left(\int d^4x\sum_{f=1}^{N_f}\psi_f^\dagger i \slashed
  \partial\psi_f\right)
\prod_{\mathcal{Q}=\pm}\prod_{I=1}^{N_{\mathcal{Q}}}\int d\xi_I
\prod_{f=1}^{N_f}\left(-V_{\mathcal{Q}}[\psi_f^\dagger,\psi_f;\xi_I]\right),
\end{align}
where the zero-mode vertex of a single instanton ($\mathcal{Q}=+$) or
antiinstanton ($\mathcal{Q}=-$) with collective coordinates
$\xi_\pm=(z_\pm,U_\pm)$ reads
\begin{align}
\label{eq:3}
V_\pm[\psi^\dagger,\psi;\xi_\pm]
&=4\pi^2\rho^2\int\frac{d^4k_1\,d^4k_2}{(2\pi)^8}\,
e^{i(k_2-k_1)z_\pm}F(k_1)F(k_2)\,
\psi^\dagger_{ai}(k_1)
\left[\frac18\gamma_\mu\gamma_\nu\gamma_\pm\right]_{ij}
\left[U_\pm\tau^\mp_\mu\tau^\pm_\nu U_\pm^\dagger\right]^a{}_b\,
\psi^{bj}(k_2),
\\
\label{eq:4}
F(k)&=-t\frac{d}{dt}\left[I_0(t)K_0(t)-I_1(t)K_1(t)\right],
\qquad t=\frac{k\rho}{2}.
\end{align}
Here $F(k)$ denotes the form factor of the zero mode, and
$\gamma_\pm=(1\pm\gamma_5)/2$ are the chiral projectors. The matrices
$\tau^\pm_\mu=(\boldsymbol\tau,\mp i)$ satisfy
$\tau^\mp_\mu\tau^\pm_\nu=\delta_{\mu\nu}+i\eta^\mp_{k\mu\nu}\tau_k$,
where $\eta^\pm_{k\mu\nu}$ stand for the 't~Hooft
symbols~\cite{tHooft:1976snw}. We follow the Euclidean conventions of
Ref.~\cite{Diakonov:1985eg} throughout this work.

A heavy quark is static at leading order in $1/m_Q$, so that its
propagator in the gluon field of Eq.~\eqref{eq:1} is given by
$(\partial_4-iA_4)^{-1}$ in the rest frame~\cite{Eichten:1989zv}. The
heavy-quark propagator $\mathcal{P}_H$ in the instanton vacuum is obtained by
averaging this expression over the collective coordinates in the
presence of the light quarks~\cite{Musakhanov:2017gym, Hong:2024ptu}:
\begin{align}
\label{eq:5}
\mathcal{P}_H ={}& \mathcal{C}\int D\psi^\dagger D\psi
\exp\left[\sum_{f=1}^{N_f}\int d^4x
\left(\psi^\dagger_fi\slashed\partial\psi_f
+\eta^\dagger_f\psi_f + \psi^\dagger_f \eta_f\right)\right]
\nonumber\\
&\times\left\langle\prod_{f=1}^{N_f}
\left(-V_+[\psi_f^\dagger,\psi_f;\xi_+]\right)\right\rangle_+^{N_+}
\left\langle\prod_{f=1}^{N_f}
\left(-V_-[\psi_f^\dagger,\psi_f;\xi_-]\right)\right\rangle_-^{N_-}
\bar w[\psi,\psi^\dagger],
\\
\label{eq:6}
\bar w[\psi,\psi^\dagger] ={}&
\left\langle\prod_{f=1}^{N_f}
\left(-V_+[\psi_f^\dagger,\psi_f;\xi_+]\right)\right\rangle_+^{-N_+}
\left\langle\prod_{f=1}^{N_f}
\left(-V_-[\psi_f^\dagger,\psi_f;\xi_-]\right)\right\rangle_-^{-N_-}
\nonumber\\
&\times\prod_{\mathcal{Q}=\pm}\prod_{I=1}^{N_{\mathcal{Q}}}\int d\xi_I
\prod_{f=1}^{N_f}\left(-V_{\mathcal{Q}}[\psi^\dagger_f,\psi_f;\xi_I]\right)\,
\left(\partial_4-iA_4\right)^{-1},
\end{align}
where $\eta_f$ and $\eta_f^\dagger$ denote the external sources of
the light quarks, and $\langle O\rangle_\pm=\int d\xi_\pm\,O$ stands
for the average over the collective coordinates $\xi_\pm$ with the
measure $d\xi=d^4z\,dU/V$ and $\int dU=1$. The
overall constant $\mathcal{C}$ absorbs the signs and factors that depend
on the conventions, and it does not affect the physical results. The
diluteness of the instanton ensemble allows us to evaluate $\bar w$
in the one-instanton approximation~\cite{Diakonov:1989un}, in which
the heavy quark interacts with one instanton or antiinstanton at a
time. In this approximation, the inverse of $\bar w$ takes the form
\begin{align}
\label{eq:7}
\bar w^{-1}[\psi,\psi^\dagger]
=\partial_4-\sum_{\mathcal{Q}=\pm}\frac{N_{\mathcal{Q}}}{W_{\mathcal{Q}}}
\int d\xi_{\mathcal{Q}}\,
\prod_{f=1}^{N_f}\left(-V_{\mathcal{Q}}[\psi^\dagger_f,\psi_f;\xi_{\mathcal{Q}}]\right)\,
\partial_4\left(w_{\mathcal{Q}}-\partial_4^{-1}\right)\partial_4 ,
\end{align}
where $W_{\mathcal{Q}}=\langle\prod_{f}(-V_{\mathcal{Q}})\rangle_{\mathcal{Q}}$ is
the one-instanton average of the zero-mode vertices in
Eq.~\eqref{eq:5}, and $w_{\mathcal{Q}}=(\partial_4-iA_{\mathcal{Q}4})^{-1}$
denotes the heavy-quark propagator in the field of a single instanton
or antiinstanton. The difference $w_{\mathcal{Q}}-\partial_4^{-1}$ vanishes
for $A_{\mathcal{Q}4}=0$, so that it contains only the terms in which the
heavy quark interacts with this field.

We now substitute Eq.~\eqref{eq:7} into Eq.~\eqref{eq:5}. The powers
$W_\pm^{N_\pm}$ of the one-instanton averages are exponentiated by
introducing the auxiliary variables $\lambda_\pm$.\footnote{We write
  the two terms of the sum in Eq.~\eqref{eq:7} as
  $(N_\pm/W_\pm)\mathcal{A}_\pm$. Since $\mathcal{A}_+$ and
  $\mathcal{A}_-$ do not commute, $\bar w$ is expanded in ordered
  products of these operators. The coefficient of each product
  depends only on the numbers $n_\pm$ of the factors
  $\mathcal{A}_\pm$, so that $W_+^{N_+}$ and $W_-^{N_-}$ are
  exponentiated independently. For $N_\pm\gg n_\pm$, each product
  obeys the relation
\begin{equation*}
W_+^{N_+}W_-^{N_-}\prod_{i=1}^{k}\frac{N_{q_i}}{W_{q_i}}\mathcal{A}_{q_i}
\simeq\int d\lambda_+d\lambda_-\,
\exp\Big[\sum_{\pm}\Big(N_\pm\ln\frac{N_\pm}{\lambda_\pm} -
N_\pm+\lambda_\pm W_\pm\Big)\Big]
\prod_{i=1}^{k}\lambda_{q_i}\mathcal{A}_{q_i},
\qquad q_i=\pm ,
\end{equation*}
  up to a normalization absorbed in $\mathcal{C}$, where the order of
  the factors is the same on both sides. The sum over all products
  yields the heavy-quark operator of Eq.~\eqref{eq:8}, for which
  $[\mathcal{A}_+,\mathcal{A}_-]=0$ is not required.}
When $\bar w$ is represented by a functional integral over the
heavy-quark fields $h$ and $h^\dagger$, the heavy-quark propagator is
expressed as
\begin{align}
\label{eq:8}
\mathcal{P}_H(y,y') ={}& \mathcal{C}\int \frac{d\lambda_+}{2\pi}
\frac{d\lambda_-}{2\pi}\,
\exp\left[\sum_{\pm}\left(N_\pm\ln\left[\frac{N_\pm}{\lambda_\pm V}
\left(\frac{4\pi^2\rho^2}{N_cM_1}\right)^{N_f}\right]-N_\pm\right)\right]
\nonumber\\
&\times \int D\psi^\dagger D\psi
\exp\left[\sum_{f=1}^{N_f}\int d^4x
\left(\psi^\dagger_fi\slashed\partial\psi_f
+ \eta^\dagger_f\psi_f + \psi^\dagger_f \eta_f\right)
+ \sum_{\mathcal{Q}=\pm}\lambda_{\mathcal{Q}}\int
  d^4z\,\det\,iJ_{\mathcal{Q}}(z)\right] 
\nonumber\\
&\times\int Dh^\dagger Dh\; h(y)h^\dagger(y')
\exp\left[\int d^4x\, d^4x'\,h^\dagger(x)
\left(i\partial_{x_4}\delta^{(4)}(x-x')\right.\right.\nonumber\\
&\qquad\qquad\left.\left. - iV\sum_{\mathcal{Q}=\pm}\lambda_{\mathcal{Q}}
\left(\frac{N_c}{4\pi^2\rho^2}\right)^{N_f}
\mathcal{O}_{\mathcal{Q}}(x,x')\right)h(x')\right],
\end{align}
where $V$ denotes the four-dimensional volume, and the operator
$\mathcal{O}_{\mathcal{Q}}$ is defined as
\begin{align}
\label{eq:9}
\mathcal{O}_{\mathcal{Q}}(x,x')
=\int d\xi_{\mathcal{Q}}\,\prod_{f=1}^{N_f}
\left(iV_{\mathcal{Q}}[\psi^\dagger_f,\psi_f;\xi_{\mathcal{Q}}]\right)\,
\left\langle x\left|\partial_4\left(w_{\mathcal{Q}}-\partial_4^{-1}\right)
\partial_4\right|x'\right\rangle .
\end{align}
It contains the zero-mode vertices of the light quarks and the
scattering amplitude of the heavy quark off the same instanton or
antiinstanton, averaged over its collective coordinates. The
determinant of the flavor matrix $J_\pm(z)$ in Eq.~\eqref{eq:8}
results from the integration of these vertices over the color
orientation at leading order in $1/N_c$~\cite{Diakonov:1995qy}. The
elements $J_{\pm,fg}$ of this matrix represent the color-singlet
currents of the light quarks with the form factors $F(k)$. We define
them together with the currents that contain the color generator
$\lambda^a/2$ and the Dirac matrix
$\sigma_{\mu\nu}=[\gamma_\mu,\gamma_\nu]/2$ as
\begin{align}
\label{eq:10}
J^{(a)}_{\pm(\mu\nu),fg}(x) = \int
\frac{d^4k_1d^4k_2}{(2\pi)^8}e^{i(k_2-k_1)x}F(k_1)F(k_2)\,
\psi^\dagger_g(k_1)\left(\frac{\lambda^a}{2}\right)
\left(\sigma_{\mu\nu}\right)\gamma_\pm\psi_f(k_2),
\end{align}
where $f$ and $g$ denote the flavor indices, and the factors in
parentheses are present only when the corresponding indices are
written.

The term with $\mathcal{O}_{\mathcal{Q}}$ in Eq.~\eqref{eq:8}
describes the interaction between the heavy quark and the $N_f$ light
flavors. For a single flavor, $N_f=1$, this term was evaluated in
Ref.~\cite{Hong:2024ptu} by integrating over the color orientation at
leading order in $1/N_c$. At the saddle point of $\lambda_\pm$, the
result is written in the present notation as
\begin{align}
\label{eq:11}
S_{\mathrm{int}}^{(1+1)} ={}& -\frac{M}{N_c}\int d^4z\,
\Bigl[J_+(z)\,\mathcal{H}_+(z)+J_+^a(z)\,\mathcal{H}^a_+(z)
+\frac14\,J_{+\mu\nu}^a(z)\,i\eta^-_{k\mu\nu}\,\mathcal{H}^a_{+,k}(z)\Bigr]
\nonumber\\
&+ \left(\left\{J_+,\mathcal{H}_+,\eta^-_{k\mu\nu} \right\}
\,\to\,\left\{J_-,\mathcal{H}_-,\eta^+_{k\mu\nu} \right\}\right),
\end{align}
where the heavy-quark bilinears are defined as
\begin{align}
\mathcal{H}^{(a)}_{\pm,(k)}(z)=\int d^4x\,d^4y\,
h^\dagger(x)
W_{\pm,(k)}(x,y,z)\left(\frac{\lambda^a}{2}\right)
h(y)
\label{eq:12}
\end{align}
with the same convention for the indices in parentheses as in
Eq.~\eqref{eq:10}. The kernels $W_\pm$ and $W_{\pm,k}$ are given in
the rest frame of the heavy quark by
\begin{align}
\label{eq:13}
W_{\pm,(k)}(x,y,z) = \delta^{(3)}(\mathbf{x}-\mathbf{y})
\left\langle x_4\left|\mathrm{tr}_2\left[\left(\tau_k\right)
\partial_4\left(w_\pm-\partial_4^{-1} \right)\partial_4\right]
\right|y_4\right\rangle,
\end{align}
where $w_\pm$ denotes the propagator in the field of an instanton or
antiinstanton that is located at $z$ and embedded in the
$\mathrm{SU}(2)$ subgroup of $\mathrm{SU}(N_c)$ with the Pauli
matrices $\tau_k$, and $\mathrm{tr}_2$ stands for the trace over the
color indices of this subgroup. The constant $M$ in
Eq.~\eqref{eq:11} is the value of $\lambda_\pm$ at the saddle point,
$M=(\lambda_\pm)_{\mathrm{s.p.}}$, which is determined
by~\cite{Diakonov:1995qy}
\begin{align}
\label{eq:14}
\int \frac{d^4k}{(2\pi)^4}\frac{M^2 F^4(k)}{k^2+M^2 F^4(k)}
= \frac{N}{4VN_c},
\qquad N=N_++N_- .
\end{align}
It corresponds to the dynamical quark mass at zero momentum,
which is $M=341$~MeV for the phenomenological values of $\rho$ and
$R$.  

For an arbitrary $N_f$, the integration over the color orientation
$U$ contains $N_f$ pairs of $U$ and $U^\dagger$ from the zero-mode
vertices and one more pair from the heavy-quark propagator
$w_{\mathcal{Q}}$, so that it takes the form $\int
dU\,\prod_{n=1}^{N_f+1}U^{a_n}{}_{d_n}U^{\dagger c_n}{}_{b_n}$. At
leading order in $1/N_c$, this integral is proportional to
$1/N_c^{N_f+1}$ and is given by a sum over the permutations of the
$N_f+1$ pairs~\cite{Chernyshev:1995gj}. The permutations that leave
the heavy-quark pair unchanged produce the determinant of the flavor
matrix, whereas the remaining ones produce its minors together with
the currents $J^a_{\pm,fg}$ and $J^a_{\pm\mu\nu,fg}$, as shown
explicitly for $N_f=2$ in Appendix~\ref{app:1}. The interaction is
then expressed as
\begin{align}
S_{\mathrm{int}}^{(N_f+1)}[\lambda_\pm]
={}&
\frac{i}{N_c}\sum_{\mathcal{Q}=\pm}\lambda_{\mathcal{Q}}
\int d^4z\,\Bigg\{\det\,iJ_{\mathcal{Q}}\;\mathcal{H}_{\mathcal{Q}}
\nonumber\\
&+\sum_{f,g=1}^{N_f}(-1)^{f+g}\det{}'_{fg}iJ_{\mathcal{Q}}\Bigg[
    iJ_{\mathcal{Q},fg}^a\,\mathcal{H}^a_{\mathcal{Q}}
 +\frac14\, iJ_{\mathcal{Q},\mu\nu,fg}^a\,
 i\eta^{-\mathcal{Q}}_{k\mu\nu}\,\mathcal{H}^a_{\mathcal{Q},k}\Bigg]
\Bigg\},
\label{eq:15}
\end{align}
where $\det'_{fg}iJ_{\mathcal{Q}}$ denotes the minor of the flavor matrix
$iJ_{\mathcal{Q}}$ obtained by deleting its $f$th row and $g$th column, so
that $(-1)^{f+g}\det'_{fg}iJ_{\mathcal{Q}}$ is the corresponding cofactor.
For $N_f=1$, the minor is unity, and Eq.~\eqref{eq:15} reduces to
Eq.~\eqref{eq:11} at the saddle point $(\lambda_\pm)_{\mathrm{s.p.}}=M$.

For $N_f\geq2$, the determinant in Eq.~\eqref{eq:8} contains products
of $N_f$ currents $J_{\pm,fg}$. We linearize it by introducing the
auxiliary matrix fields $\mathcal{M}_\pm(z)$ in flavor space, in
terms of which its exponential is represented in the saddle-point
approximation as~\cite{Diakonov:1995qy}
\begin{align}
&\exp\left[
\lambda_\pm
\int d^4z\,
\det\!\left(i J_\pm\right)
\right]
\nonumber\\
&\qquad\propto
\int D\mathcal{M}_\pm\,
\exp\left\{\int d^4z
\left[
-(N_f-1)
\lambda_\pm^{-\frac{1}{N_f-1}}
\left(
\det\mathcal{M}_\pm
\right)^{\frac{1}{N_f-1}}
+
 i\,\mathrm{tr}_f
\left(
\mathcal{M}_\pm J_\pm
\right)
\right]\right\},
\label{eq:16}
\end{align}
where $\mathrm{tr}_f$ denotes the trace over flavor.
A single heavy quark shifts the saddle point of the light sector only
by $O(1/N)$, and $N\propto V$ grows with the volume. To the
accuracy considered here the saddle-point values are therefore those
of the light sector alone. For constant auxiliary fields
$\mathcal{M}_\pm$, the value of $\lambda_\pm$ at the saddle point is
given by~\cite{Diakonov:1995qy}
\begin{align}
\label{eq:17}
    \left(\lambda_\pm\right)_{\mathrm{s.p.}}
    =
    \left(\frac{V}{N_\pm}\right)^{N_f-1}
    \det\mathcal{M}_\pm .
\end{align}
We parametrize the auxiliary fields as
$\mathcal{M}_\pm(x)=M\,U_\pm(x)$ with $U_+=U$ and $U_-=U^\dagger$,
where the constant $M$ is again determined by Eq.~\eqref{eq:14}, and
$U(x)\in \mathrm{SU}(N_f)$ denotes the chiral field.
We insert this parametrization into Eq.~\eqref{eq:16} and replace the
exponential of the determinant in Eq.~\eqref{eq:8} by the result. The
kinetic term of the light quarks is then combined with the term
$i\,\mathrm{tr}_f(\mathcal{M}_\pm J_\pm)$ into the nonlocal effective
chiral action of the light quarks~\cite{Diakonov:1995ea,
  Diakonov:2002fq}, which is written as
\begin{align}
S_l = -\int d^4x\,\psi^\dagger\left[i\slashed{\partial}
+iM F(-i\overleftarrow{\partial})\,U^{\gamma_5}
F(i\overrightarrow{\partial})\right]\psi,
\label{eq:18}
\end{align}
where $U^{\gamma_5}$ is defined as $U\gamma_+ + U^\dagger\gamma_-$.
The saddle-point condition for the auxiliary fields relates them to
the average $\langle J_\pm\rangle$ of the flavor matrix $J_\pm$ over
the light-quark fields with the action $S_l$. When
Eq.~\eqref{eq:17} is inserted into this condition, the determinant
$\det\langle iJ_\pm\rangle$ and the adjugate matrix
$\mathrm{adj}\langle iJ_\pm\rangle$ are expressed as
\begin{align}
(\lambda_\pm)_{\mathrm{s.p.}}\,
\det\langle iJ_\pm\rangle
&=
\frac{N_\pm}{V},
\label{eq:19}
\\
(\lambda_\pm)_{\mathrm{s.p.}}\,
\mathrm{adj}\langle iJ_\pm\rangle
&=
M\,U_\pm .
\label{eq:20}
\end{align}

We evaluate the interaction in Eq.~\eqref{eq:15} at the saddle point
of $\lambda_\pm$. The flavor matrix $J_\pm$ of the color-singlet
currents defined in Eq.~\eqref{eq:10} is decomposed into its average
$\langle J_\pm\rangle$ and the fluctuation
$\delta J_\pm=J_\pm-\langle J_\pm\rangle$. Its determinant is
expanded to linear order in $\delta J_\pm$ as
$\det iJ_\pm\simeq\det\langle iJ_\pm\rangle
+\mathrm{tr}_f\bigl[\mathrm{adj}\langle iJ_\pm\rangle\,i\, \delta
J_\pm\bigr]$. Inserting Eqs.~\eqref{eq:19} and \eqref{eq:20} into this
expansion, we obtain the first term of Eq.~\eqref{eq:15} as
\begin{align}
    S_{\mathrm{int},1,\pm} =
    \frac{i}{N_c}\frac{N_\pm}{V}\int d^4z\,\mathcal{H}_\pm(z)
    -\frac{M}{N_c}\int d^4z\,\mathrm{tr}_f\left[U_\pm(z)\, \delta
  J_\pm(z)\right]\mathcal{H}_\pm(z).
\label{eq:21}
\end{align}
Equation~\eqref{eq:21} contains the self-energy of the heavy
quark~\cite{Diakonov:1989un}, which is proportional to the density
$N_\pm/V$, and the color-singlet coupling of the heavy-quark bilinear
$\mathcal{H}_\pm$ to the fluctuation $\delta J_\pm$ of the
light-quark currents.

In contrast to the color-singlet coupling in Eq.~\eqref{eq:21}, the
color-exchange interaction in Eq.~\eqref{eq:15} is evaluated without
an expansion in $\delta J_\pm$, because the averages of the currents
$J^a_{\pm,fg}$ and $J^a_{\pm\mu\nu,fg}$ over the light-quark fields
vanish. Each of these currents is multiplied by a cofactor of
$iJ_\pm$, so that the sum over the flavor indices is written in terms
of the adjugate matrix as
\begin{align}
\label{eq:22}
\sum_{f,g=1}^{N_f}
(-1)^{f+g}\det{}'_{fg}iJ_\pm\,X_{\pm,fg}
=
\mathrm{tr}_f
\left[
\mathrm{adj}(iJ_\pm)\,X_\pm
\right],
\end{align}
where $X_{\pm,fg}$ stands for the expression in square brackets in
Eq.~\eqref{eq:15}. Since the matrix $X_\pm$ is linear in the currents
$J^a_\pm$ and $J^a_{\pm\mu\nu}$, it is already of first order in the
fluctuations. The adjugate matrix $\mathrm{adj}(iJ_\pm)$ in
Eq.~\eqref{eq:22} is therefore replaced by
$\mathrm{adj}\langle iJ_\pm\rangle$ of Eq.~\eqref{eq:20}.
Adding the color-exchange interaction to Eq.~\eqref{eq:21} and
summing over $\mathcal{Q}=\pm$, we obtain the full interaction of
Eq.~\eqref{eq:15} at the saddle point of $\lambda_\pm$ as
\begin{align}
S_{\mathrm{int}}^{(N_f+1)}
={}&
\frac{1}{N_c}\sum_{\mathcal{Q}=\pm}\int d^4z\,
\Bigg\{
i\,\frac{N_{\mathcal{Q}}}{V}\,\mathcal{H}_{\mathcal{Q}}(z)
-M\,\mathrm{tr}_f\left[U_{\mathcal{Q}}(z)\,\delta
     J_{\mathcal{Q}}(z)\right] \mathcal{H}_{\mathcal{Q}}(z)
\nonumber\\
&\quad
-M\,\mathrm{tr}_f\left[U_{\mathcal{Q}}(z)\,J^a_{\mathcal{Q}}(z)\right]
  \mathcal{H}^a_{\mathcal{Q}}(z)
-\frac{M}{4}\,\mathrm{tr}_f\left[U_{\mathcal{Q}}(z)\,J^a_{\mathcal{Q},\mu\nu}(z)
  \right]i\eta^{-\mathcal{Q}}_{k\mu\nu}\,\mathcal{H}^a_{\mathcal{Q},k}(z)
\Bigg\}.
\label{eq:23}
\end{align}
The self-energy of the heavy quark in Eq.~\eqref{eq:23} contains no
light-quark fields. It is bilinear in the field $h$ and shifts the
heavy-quark mass by $\Delta M_Q$~\cite{Diakonov:1989un}. We add it to
the free action of the field $h$ in Eq.~\eqref{eq:8} and express the
sum as
\begin{align}
S_{h}=-\int d^4x\,h^\dagger\left(i\partial_4+i\Delta M_Q\right)h .
\label{eq:24}
\end{align}
The functional integral over $h$ and $h^\dagger$ is weighted by
$\exp(-S_h)$. The corresponding propagator
$\mathcal{P}_h(q_4)=P_+/(q_4-i\Delta M_Q)$ decreases with the Euclidean time
$\tau$ as $\theta(\tau)e^{-\Delta M_Q\tau}$, where
$P_+=(1+\gamma_4)/2$ denotes the projector for the heavy quark at
rest. The mass shift $\Delta M_Q$ was evaluated in
Refs.~\cite{Diakonov:1989un, Yakhshiev:2016keh}. The 
self-energy in Eq.~\eqref{eq:23} yields $\Delta
M_Q\approx 68$~MeV, where the density is given by
$N/V=R^{-4}$.

The color-exchange interaction in Eq.~\eqref{eq:23} contains the
color generators $\lambda^a/2$ in pairs, one in a light-quark current
and the other in a heavy-quark bilinear. The sum over $a$ in each
pair is evaluated as
\begin{align}
\sum_{a=1}^{N_c^2-1}
\left(\frac{\lambda^a}{2}\right)_{ij}
\left(\frac{\lambda^a}{2}\right)_{kl}
=
\frac12
\left(
\delta_{il}\delta_{kj}
-\frac1{N_c}\delta_{ij}\delta_{kl}
\right),
\label{eq:25}
\end{align}
where $i,j$ and $k,l$ denote the color indices of the light-quark and
heavy-quark fields, respectively. At leading order in $1/N_c$, only
the product $\delta_{il}\delta_{kj}$ remains, which contracts the
color index of each light-quark field with that of a heavy-quark
field. This interaction is therefore rearranged into products of the
color-singlet bilinears $\psi^\dagger h$ and $h^\dagger\psi$. As will
be shown in Sec.~\ref{sec:3}, the contributions of the instantons and
antiinstantons are combined when Eq.~\eqref{eq:23} is expressed in
terms of the dynamical quark fields.

\section{Effective chiral action with heavy-quark spin symmetry}
\label{sec:3}
In this section, we express the effective chiral action of the light
quarks in Eq.~\eqref{eq:18} and the heavy--light interaction in
Eq.~\eqref{eq:23} in terms of the dynamical quark fields. Although
this action remains the same, these fields simplify the bosonization
that includes the heavy quark, in which chiral symmetry is combined
with HQSS. The chiral field $U$
transforms under $\mathrm{SU}(N_f)_L\times\mathrm{SU}(N_f)_R$ as
\begin{align}
    \label{eq:26}
    U(x)\to R\,U(x)\,L^\dagger,
\end{align}
where $L$ and $R$ denote the matrices of $\mathrm{SU}(N_f)_L$ and
$\mathrm{SU}(N_f)_R$, respectively. The field $\xi(x)$ is defined by
\begin{align}
    \label{eq:27}
    U(x)=\xi^2(x).
\end{align}
It transforms as $\xi\to R\xi g^\dagger=g\xi L^\dagger$, where the
second equality determines the matrix $g(x)\in\mathrm{SU}(N_f)_V$ as
a function of $L$, $R$, and $\xi(x)$. The dynamical quark fields
$\chi$ and $\chi^\dagger$ are introduced by
\begin{align}
    \psi=\Omega\chi,
    \qquad
    \psi^\dagger=\chi^\dagger\Omega,
    \label{eq:28}
\end{align}
where $\Omega$ is defined as $\xi^\dagger\gamma_+ + \xi\gamma_-$.
Since $\psi$ and $\psi^\dagger$ are independent Grassmann variables
in Euclidean space, $\psi^\dagger$ need not be equal to
$\chi^\dagger\Omega^\dagger$. We choose
$\psi^\dagger=\chi^\dagger\Omega$ in Eq.~\eqref{eq:28}, because the
identity $\Omega U^{\gamma_5}\Omega=1$ then reduces the matrix
$U^{\gamma_5}$ in Eq.~\eqref{eq:18} to unity. The chiral
transformation of the field $\chi$ is then given by
\begin{align}
    \label{eq:29}
    \chi\to g(x)\chi .
\end{align}

The redefinition in Eq.~\eqref{eq:28} is a local axial rotation,
under which the measure for the quark fields is not invariant. Its
Jacobian yields the chiral anomaly~\cite{Fujikawa:1979ay} and
produces the Wess--Zumino--Witten term~\cite{Wess:1971yu,
  Witten:1983tw}. This term vanishes for $U=1$, and for $N_f=2$ it
vanishes for any $U$ in the absence of external flavor gauge
fields. Applying the derivative $i\partial_\mu$ to $\psi=\Omega\chi$, we
obtain the covariant derivative $iD_\mu^\chi$ of the field $\chi$ as
\begin{align}
    i\partial_\mu(\Omega\chi)
    =\Omega\,iD_\mu^\chi\chi,
    \qquad
    iD_\mu^\chi
    =i\partial_\mu+V_\mu+A_\mu\gamma_5 ,
    \label{eq:30}
\end{align}
where
\begin{align}
    \label{eq:31}
    V_\mu
    &=
    \frac{i}{2}
    \left(
        \xi\partial_\mu\xi^\dagger
        +\xi^\dagger\partial_\mu\xi
    \right),
    \qquad
    V_\mu
    \to
    gV_\mu g^\dagger+g\,i\partial_\mu g^\dagger ,
    \\
    \label{eq:32}
    A_\mu
    &=
    \frac{i}{2}
    \left(
        \xi\partial_\mu\xi^\dagger
        -\xi^\dagger\partial_\mu\xi
    \right),
    \qquad
    A_\mu
    \to
    gA_\mu g^\dagger .
\end{align}
Consequently, the covariant derivative of the field $\chi$ transforms
as $D_\mu^\chi\chi\to gD_\mu^\chi\chi$, which has the same form as
Eq.~\eqref{eq:29}. The derivative of $\psi^\dagger=\chi^\dagger\Omega$
is obtained in the same way as Eq.~\eqref{eq:30} and is written as
$-i\partial_\mu\psi^\dagger
=\chi^\dagger(-i\overleftarrow{D}^\chi_\mu)\Omega$. Here, the
covariant derivative acts to the left on $\chi^\dagger$ and is
defined as
$\chi^\dagger(-i\overleftarrow{D}^\chi_\mu)
=-i\partial_\mu\chi^\dagger+\chi^\dagger(V_\mu-A_\mu\gamma_5)$.
Since Eq.~\eqref{eq:30} and the relation for $\psi^\dagger$ hold for
every derivative in the form factor $F$, its action on $\psi$ and
$\psi^\dagger$ is expressed as
\begin{align}
    F(i\overrightarrow{\partial})\psi
    = \Omega F(i\overrightarrow{D}^\chi)\chi,
    \qquad
    \psi^\dagger F(-i\overleftarrow{\partial})
    = \chi^\dagger F(-i\overleftarrow{D}^\chi)\Omega .
    \label{eq:33}
\end{align}
Inserting Eqs.~\eqref{eq:28}, \eqref{eq:30}, and \eqref{eq:33} into
Eq.~\eqref{eq:18}, we obtain the effective chiral action in terms of
the dynamical quark fields as~\cite{Manohar:1983md, Diakonov:1997sj}
\begin{align}
    S_{l}
    =
    -\int d^4x\,
    \chi^\dagger
    \left[
        i\slashed D^\chi
        +
        iM
        F(-i\overleftarrow D^\chi)
        F(i\overrightarrow D^\chi)
    \right]
    \chi .
    \label{eq:34}
\end{align}
Equation~\eqref{eq:34} is identical to Eq.~\eqref{eq:18}, since it
results solely from the substitution of $\psi=\Omega\chi$ and
$\psi^\dagger=\chi^\dagger\Omega$.

The heavy--light interaction in Eq.~\eqref{eq:23} is expressed in
terms of the dynamical quark fields by the same substitution. Since
the time components of the instanton and antiinstanton fields differ
only in sign, $A_{-4}=-A_{+4}$, the kernels in Eq.~\eqref{eq:13}
satisfy $W_+=W_-$ and $W_{+,k}=-W_{-,k}$, which are denoted by $W$
and $W_k$, respectively. The bilinears in Eq.~\eqref{eq:12} then
reduce to $\mathcal{H}^{(a)}_\pm=\mathcal{H}^{(a)}$ and
$\mathcal{H}^a_{\pm,k}=\pm\mathcal{H}^a_k$, where
$\mathcal{H}^{(a)}$ and $\mathcal{H}^a_k$ contain the kernels $W$ and
$W_k$, respectively. The flavor traces with $J^{(a)}_+$ and
$J^{(a)}_-$ in Eq.~\eqref{eq:23} are multiplied by the same bilinear,
so that their sum contains the matrix $U^{\gamma_5}$ as in
Eq.~\eqref{eq:18}. This sum is therefore written as
\begin{align}
    \mathrm{tr}_f\left[U J^{(a)}_+ + U^\dagger J^{(a)}_-\right]
    =
    \chi^\dagger(z)F(-i\overleftarrow D^\chi)
    \left(\frac{\lambda^a}{2}\right)F(i\overrightarrow D^\chi)\chi(z).
    \label{eq:35}
\end{align}
The color-singlet part in Eq.~\eqref{eq:21} is expressed as
\begin{align}
    S_{\mathrm{int.\, s}}
    =-\frac{M}{N_c}\int d^4z\,
    :\chi^\dagger(z)F(-i\overleftarrow D^\chi)
    F(i\overrightarrow D^\chi)\chi(z):\,
    \mathcal{H}(z),
    \label{eq:36}
\end{align}
where $:X:$ denotes the normal product of the bilinear $X$, which is
defined as $X-\langle X\rangle$ and results from
$\delta J_\pm=J_\pm-\langle J_\pm\rangle$.

We now express the color-exchange interaction in Eq.~\eqref{eq:23} by
products of the color-singlet heavy--light bilinears, as discussed
below Eq.~\eqref{eq:25}. The Dirac indices are rearranged by the Fierz
identity. Since the heavy-quark field satisfies $h=P_+h$, only eight of the
sixteen Dirac matrices in this identity remain independent. The
tensor matrices, in particular, reduce to the transverse vector and
axial-vector ones. We choose the independent matrices as
\begin{align}
    \label{eq:37}
    \mathcal{B}_{\mathrm{static}}
    =
    \left\{
        \mathbf{1},\,
        \gamma_5,\,
        \gamma_\mu^\perp,\,
        i\gamma_\mu^\perp\gamma_5
    \right\},
\end{align}
where $\gamma_\mu^\perp$ is defined as $\gamma_\mu-v_\mu\slashed v$,
and $v=(\mathbf{0},1)$ denotes the velocity of the heavy quark at
rest. At leading order in $1/N_c$, the color-exchange interaction is
given in this basis by
\begin{align}
S_{\mathrm{int.\, ex}}
={}&
\frac{M}{4N_c}
\sum_{\Gamma,\Gamma'\in\mathcal{B}_{\mathrm{static}}}
\int d^4z\,d^4x\,d^4y\,
 h^\dagger(x)\Gamma F(i\overrightarrow D^\chi)\chi(z)
\nonumber\\
&\times\left[
\delta_{\Gamma\Gamma'}W(x,y,z)
+\mathcal{C}^{k}_{\Gamma'\Gamma}W_k(x,y,z)
\right]
\chi^\dagger(z)F(-i\overleftarrow D^\chi)\Gamma' h(y).
\label{eq:38}
\end{align}
The matrix $\alpha^k=i\gamma_4\gamma_k$ results from the Dirac
matrices $\sigma_{\mu\nu}\gamma_\pm$ of the currents
$J^a_{\pm\mu\nu}$ in Eq.~\eqref{eq:23}, which are combined with the
't~Hooft symbols. It acts on the Dirac index of the light quark. Its
product with $\Gamma P_+$ is expanded in the basis of
Eq.~\eqref{eq:37} as
\begin{align}
\alpha^k\Gamma P_+
=
\sum_{\Gamma'\in\mathcal{B}_{\mathrm{static}}}
\mathcal{C}^{k}_{\Gamma'\Gamma}\,\Gamma'P_+ ,
\label{eq:39}
\end{align}
which defines the coefficients $\mathcal{C}^k_{\Gamma'\Gamma}$ in
Eq.~\eqref{eq:38}. The indices $\Gamma'$ and $\Gamma$ label the rows
and columns of the matrix $\mathcal{C}^k$, respectively. This matrix
is Hermitian but not symmetric. Since $P_+\alpha^kP_+=0$, its
diagonal elements $\mathcal{C}^k_{\Gamma\Gamma}$ vanish. The matrix
$\mathcal{C}^k$ itself does not vanish, because $\alpha^k$ in
Eq.~\eqref{eq:39} is multiplied by the projector $P_+$ on the right
side only. The kernel $W_k$ in Eq.~\eqref{eq:38} therefore couples
only the bilinears with different Dirac matrices,
$\Gamma\neq\Gamma'$.

When the color-singlet part in Eq.~\eqref{eq:36} is expressed by
products of the color-singlet heavy--light bilinears, the
rearrangement of the color indices produces an additional factor of
$1/N_c$. This part is therefore suppressed by $1/N_c$ relative to the
color-exchange interaction in Eq.~\eqref{eq:38}. We neglect it, since
the heavy--light interaction is derived at leading order in $1/N_c$.
The other part of Eq.~\eqref{eq:21}, the self-energy of the heavy
quark, is already included in Eq.~\eqref{eq:24}.
We abbreviate Eq.~\eqref{eq:38} as
\begin{align}
S_{\mathrm{int.\, ex}}
=
g_0\int_A\int_B
\overline{\mathcal{J}}_A
\mathbb{W}_{AB}
\mathcal{J}_B,
\label{eq:40}
\end{align}
where $g_0=M/(4N_c)$, and the heavy--light bilinears are defined as
$\mathcal{J}_\Gamma(x,z)=\chi^\dagger(z)
F(-i\overleftarrow D^\chi)\Gamma h(x)$ and
$\overline{\mathcal{J}}_\Gamma(x,z)=h^\dagger(x)\Gamma
F(i\overrightarrow D^\chi)\chi(z)$. The indices $A=(\Gamma,x,z)$ and
$B=(\Gamma',y,z')$ combine the Dirac matrix with the coordinates of
the heavy and light quarks, so that $\int_A$ stands for
$\sum_\Gamma\int d^4x\,d^4z$. The kernel $\mathbb{W}_{AB}$ is defined
as
\begin{align}
\mathbb{W}_{AB}=\mathbb{W}_{\Gamma xz;\Gamma'yz'}
=
\delta^{(4)}(z-z')
\left[
\delta_{\Gamma\Gamma'}W(x,y,z)
+
\mathcal{C}^{k}_{\Gamma'\Gamma}W_k(x,y,z)
\right].
\label{eq:41}
\end{align}

Following Ref.~\cite{Nowak:1992um}, we bosonize the color-exchange
interaction in Eq.~\eqref{eq:40} by introducing the bilocal auxiliary
fields $\Phi_A$ and $\bar\Phi_A$. The effective chiral action is then
written as
\begin{align}
\label{eq:42}
S_{\mathrm{eff}}
=
S_{l}+S_{h}+S_{hl},
\end{align}
where $S_l$ and $S_{h}$ can be found in Eq.~\eqref{eq:34} (or
Eq.~\eqref{eq:18}) and Eq.~\eqref{eq:24}, respectively. 
The action $S_{hl}$ for the heavy-light quark system is given by
\begin{align}
S_{hl} &= g_0^{-1}\int_A\int_B\bar\Phi_A\mathbb{W}^{-1}_{AB}\Phi_B
+\int_A\left(\overline{\mathcal{J}}_A\Phi_A-\bar\Phi_A\mathcal{J}_A\right),
\label{eq:43}
\end{align}
and $\mathbb{W}^{-1}$ denotes the inverse of the kernel $\mathbb{W}$
with respect to the indices $A$ and $B$. Integrating over the fields
of the heavy and light quarks, we obtain the effective action in terms
of the auxiliary fields 
\begin{align}
S_{\Phi}[\Phi,\bar\Phi;U] =
g_0^{-1}\,\bar\Phi\mathbb{W}^{-1}\Phi
-\mathrm{Tr}\ln\left[1+\mathcal{P}_\chi\,\overline{\mathcal{C}}[\bar\Phi]\,
  \mathcal{P}_h\,\mathcal{C}[\Phi]\right],
\label{eq:44}
\end{align}
where $\mathcal{P}_\chi$ denotes the propagator of the light quarks
with the action $S_l$, and $\mathrm{Tr}$ stands for the trace over the
space-time and internal spaces. The vertices $\mathcal{C}[\Phi]$ and
$\overline{\mathcal{C}}[\bar\Phi]$ are defined by
$\overline{\mathcal{J}}_A\Phi_A$ and $\bar\Phi_A\mathcal{J}_A$ in
Eq.~\eqref{eq:43}, respectively. Equation~\eqref{eq:44} constitutes
the bosonized form of the heavy--light interaction induced by the
instantons. We expand the logarithm in Eq.~\eqref{eq:44} to first order in the
product $\mathcal{P}_\chi\,\overline{\mathcal{C}}[\bar\Phi]\,
\mathcal{P}_h\,\mathcal{C}[\Phi]$, which is bilinear in the auxiliary
fields $\bar\Phi$ and $\Phi$, and obtain the quadratic action of these
fields as
\begin{align}
S_{\Phi}^{(2)}
={}&
g_0^{-1}\int_A\int_B\bar\Phi_A\,\mathbb{W}^{-1}_{AB}\,\Phi_B
-\int_A\int_B\bar\Phi_A\,\Pi_{AB}\,\Phi_B ,
\label{eq:45}
\end{align}
where the heavy--light polarization operator
$\Pi_{AB}=\Pi_{\Gamma\Gamma'}(x,z;y,z')$ is defined as
\begin{align}
{\Pi_{\Gamma\Gamma'}(x,z;y,z')}
=
N_c\,\mathrm{tr}_{D}
\left[
\Gamma'
F(i\overrightarrow D^\chi_{z'})
\mathcal{P}_\chi(z',z)
F(-i\overleftarrow D^\chi_z)
\Gamma
\mathcal{P}_h(x,y)
\right].
\label{eq:46}
\end{align}
Here, $\mathrm{tr}_D$ denotes the trace over the Dirac indices.

We now determine the chiral transformation of the auxiliary fields
from the products $\overline{\mathcal{J}}_A\Phi_A$ and
$\bar\Phi_A\mathcal{J}_A$ in Eq.~\eqref{eq:43}. The heavy-quark field
$h$ remains unchanged under
$\mathrm{SU}(N_f)_L\times\mathrm{SU}(N_f)_R$, whereas the dynamical
quark fields transform as $\chi\to g\chi$ in Eq.~\eqref{eq:29} and
$\chi^\dagger\to\chi^\dagger g^\dagger$. These products are therefore
invariant when the auxiliary fields transform as
\begin{align}
 \Phi_\Gamma(x,z)\to\Phi_\Gamma(x,z)\,g^\dagger(z),
 \qquad
 \bar\Phi_\Gamma(x,z)\to g(z)\,\bar\Phi_\Gamma(x,z),
 \label{eq:47}
\end{align}
where the matrix $g$ is taken at the coordinate $z$ of the light
quark. The form factor and the propagator of the light quarks in
Eq.~\eqref{eq:46} are changed to $g\,F(iD^\chi)\,g^\dagger$ and
$g(z')\,\mathcal{P}_\chi(z',z)\,g^\dagger(z)$, respectively.
Consequently, the quadratic action in Eq.~\eqref{eq:45} is invariant
under the chiral transformation.
The action $S_h$ in Eq.~\eqref{eq:24} contains only the derivative
$\partial_4$ with respect to time, because the heavy quark is at
rest. It is therefore invariant under the transformation
$h(x)\to e^{i\alpha(\mathbf{x})}h(x)$ and
$h^\dagger(x)\to h^\dagger(x)e^{-i\alpha(\mathbf{x})}$, the phase
$\alpha(\mathbf{x})$ of which does not depend on the time $x_4$.
As in the case of the chiral transformation, the products
$\overline{\mathcal{J}}_A\Phi_A$ and $\bar\Phi_A\mathcal{J}_A$ in
Eq.~\eqref{eq:43} remain unchanged when the auxiliary fields
$\Phi_\Gamma(x,z)$ and $\bar\Phi_\Gamma(x,z)$ are multiplied by the
phases $e^{i\alpha(\mathbf{x})}$ and $e^{-i\alpha(\mathbf{x})}$,
respectively. Since the kernels in Eq.~\eqref{eq:13} and the
propagator $\mathcal{P}_h(x,y)$ of the heavy quark are proportional
to $\delta^{(3)}(\mathbf{x}-\mathbf{y})$, the quadratic action
in Eq.~\eqref{eq:45} is also invariant under this transformation.
Consequently, the heavy quark remains at its spatial position
$\mathbf{x}$. We define its position relative to the light quark
as $\mathbf{r}=\mathbf{x}-\mathbf{z}$ and denote the
magnitude and the direction of $\mathbf{r}$ by $r=|\mathbf{r}|$
and $\hat{\mathbf{r}}=\mathbf{r}/r$, respectively.

We classify the dependence of the auxiliary fields on the direction
$\hat{\mathbf{r}}$ by the orbital angular momentum $\ell$. The kernels
in Eq.~\eqref{eq:13} depend on $\hat{\mathbf{r}}$ only through the
time component $A_{\pm4}$ of the instanton field, which is
proportional to $\hat{\mathbf{r}}\cdot\boldsymbol{\tau}$, as shown in
Appendix~\ref{app:2}. Evaluating the trace over color in
Eq.~\eqref{eq:13}, we obtain the kernels $W$ and $W_k$ as
\begin{align}
 W(x,y,z)=\delta^{(3)}(\mathbf{x}-\mathbf{y})\,w(r;\tau,\tau'),
 \qquad
 W_k(x,y,z)=i\,\delta^{(3)}(\mathbf{x}-\mathbf{y})\,\hat
  r_k\,w_\tau(r;\tau,\tau'),
 \label{eq:48}
\end{align}
where $w$ and $w_\tau$ are functions of the distance $r$ and of the
times $\tau=x_4-z_4$ and $\tau'=y_4-z_4$. The kernel $W$ depends on
$\mathbf{r}$ only through the distance $r$ and therefore conserves
$\ell$, whereas the kernel $W_k$ contains the factor $\hat r_k$ and
changes $\ell$ by one unit. The polarization operator in
Eq.~\eqref{eq:46} changes the relative position $\mathbf{r}$ only by
the propagation of the light quark from $z$ to $z'$, since the
heavy quark remains at $\mathbf{x}$. For $U=1$, the propagator
$\mathcal{P}_\chi(z',z)$ depends only on the difference $z'-z$. Its
part proportional to $\boldsymbol{\gamma}\cdot(\mathbf{z}'-\mathbf{z})$
also raises or lowers $\ell$ by one unit, whereas the remaining parts
are invariant under spatial rotations and leave $\ell$ unchanged.

Under the parity transformation, the dynamical quark field
$\chi(\mathbf{x},x_4)$ is replaced by $\gamma_4\chi(-\mathbf{x},x_4)$.
The heavy-quark field changes only its argument, because it satisfies
$\gamma_4h=h$. The bilinear $h^\dagger\Gamma\chi$ is therefore
multiplied by the sign $\eta_\Gamma$, which is defined by
$\gamma_4\Gamma\gamma_4=\eta_\Gamma\Gamma$ and represents the intrinsic
parity of this bilinear. The sign $\eta_\Gamma$ is negative for the
pseudoscalar and vector matrices, $\gamma_5$ and $\gamma_k$, and
positive for the scalar and axial-vector matrices, $\mathbf{1}$ and
$i\gamma_k\gamma_5$. For $U=1$, the auxiliary fields transform in the
same way as the bilinears,
$\Phi_\Gamma(x,z)\to\eta_\Gamma\Phi_\Gamma(\tilde x,\tilde z)$, where
the tilde denotes the reflection of the spatial coordinates,
$\tilde x=(-\mathbf{x},x_4)$. Since this transformation reverses the
relative position, $\mathbf{r}\to-\mathbf{r}$, the component of
$\Phi_\Gamma$ with the orbital angular momentum $\ell$ has the parity
$\eta_\Gamma(-1)^\ell$.

We now examine how the kernel $\mathbb{W}_{AB}$ in Eq.~\eqref{eq:41}
and the polarization operator $\Pi_{AB}$ in Eq.~\eqref{eq:46} change
the signs $\eta_\Gamma$ and $(-1)^\ell$. The kernel $W$ is multiplied
by $\delta_{\Gamma\Gamma'}$ and changes neither of them. The kernel
$W_k$, which changes $\ell$ by one unit, is multiplied by the
coefficient $\mathcal{C}^k_{\Gamma'\Gamma}$. This coefficient vanishes
unless $\eta_{\Gamma'}=-\eta_\Gamma$, because the matrix $\alpha^k$ in
Eq.~\eqref{eq:39} anticommutes with $\gamma_4$. In the polarization
operator, the propagator $\mathcal{P}_h$ is proportional to the
projector $P_+$. Because of the relations
$\mathrm{tr}_D[P_+\Gamma'\Gamma]=2\delta_{\Gamma\Gamma'}$ and
$\gamma_4\Gamma=\eta_\Gamma\Gamma\gamma_4$, the parts of the
propagator $\mathcal{P}_\chi$ proportional to $\mathbf{1}$ and
$\gamma_4$ yield $\Pi_{\Gamma\Gamma'}\propto\delta_{\Gamma\Gamma'}$.
The part proportional to
$\boldsymbol{\gamma}\cdot(\mathbf{z}'-\mathbf{z})$, which raises or
lowers $\ell$ by one unit, leads to a nonvanishing
$\Pi_{\Gamma\Gamma'}$ only for $\eta_{\Gamma'}=-\eta_\Gamma$. The two
signs are thus either both conserved or both reversed, so that the
quadratic action in Eq.~\eqref{eq:45} conserves the parity
$\eta_\Gamma(-1)^\ell$. Since $\mathbb{W}_{AB}$ and $\Pi_{AB}$ are
invariant under spatial rotations, the total angular momentum $J$ of
the heavy and light quarks is conserved as well.

The action $S_h$ in Eq.~\eqref{eq:24} and the heavy-quark bilinears in
Eq.~\eqref{eq:12} contain no Dirac matrix between the fields
$h^\dagger$ and $h$. Both $S_h$ and the heavy--light interaction in
Eq.~\eqref{eq:23} are therefore invariant under the rotation of the
heavy-quark spin, $h\to R_Qh$ and $h^\dagger\to h^\dagger
R_Q^\dagger$, which constitutes HQSS. Since the total angular momentum
$J$ is conserved as well, the angular momentum $j$ of the light
degrees of freedom is conserved separately. We restrict the auxiliary
fields to $j=\frac12$, which corresponds to $\ell=0$ and $1$. The
fields with $j\geq\frac32$, which start with the doublets
$(1^+,2^+)$ and $(1^-,2^-)$, are not considered in the present work.
For $j=\frac12$, the components with $J=0$ and $J=1$ are combined
into the doublet fields, which are defined as
\begin{align}
 \mathbf{\Phi}^{(\ell)}_-
 &=
 P_+
 \left[
 \Phi^{1^-}_{k,\ell}\,\gamma_k
 -
 \Phi^{0^-}_{\ell}\,\gamma_5
 \right],
 &
 \mathbf{\Phi}^{(\ell)}_+
 &=
 P_+
 \left[
 \Phi^{1^+}_{k,\ell}\,i\gamma_k\gamma_5
 -
 \Phi^{0^+}_{\ell}
 \right],
 \qquad \ell=0,1 ,
 \label{eq:49}
\end{align}
where $\Phi^{0^\pm}_\ell$ and $\Phi^{1^\pm}_{k,\ell}$ denote the
fields with $J^P=0^\pm$ and $1^\pm$, respectively. Since the projector
$P_+$ in Eq.~\eqref{eq:49} acts on the Dirac index of the heavy quark,
the rotation of the heavy-quark spin transforms the doublet fields as
\begin{align}
 \mathbf{\Phi}^{(\ell)}_X\to R_Q\,\mathbf{\Phi}^{(\ell)}_X ,\qquad X=-,+ .
 \label{eq:50}
\end{align}
The matrix $R_Q$ mixes the components of each doublet field with
$J=0$ and $J=1$ but does not change $\ell$. Consequently, the
quadratic action in Eq.~\eqref{eq:45} is the same for these two
components, which are therefore degenerate.

The auxiliary fields $\Phi_\Gamma$ with $j=\frac12$ are expressed in
terms of the doublet fields as
\begin{align}
 \sum_{\Gamma\in\mathcal{B}_{\mathrm{static}}}\Phi_\Gamma(x,z)\,P_+\Gamma
 =
 \sum_{X=-,+}
 \Big[\mathbf{\Phi}^{(0)}_X+\mathbf{\Phi}^{(1)}_X\slashed{\hat r}_\perp\Big],
 \label{eq:51}
\end{align}
where $\slashed{\hat r}_\perp$ is defined as $\gamma_\mu^\perp\hat
r_\mu$ with $\hat r_\mu=(\hat{\mathbf{r}},0)$. Comparing the
coefficients of the matrices $P_+\Gamma$ on both sides of
Eq.~\eqref{eq:51}, we obtain the auxiliary fields as
\begin{align}
 \Phi_{\gamma_5}&=-\Phi^{0^-}_0-i\,\hat{\mathbf{r}}\cdot\mathbf{\Phi}^{1^+}_1,
 &
 \Phi_{\gamma_k}&=\Phi^{1^-}_{k,0}-\Phi^{0^+}_1\hat r_k-i\big(\mathbf{\Phi}^{1^+}_1\times\hat{\mathbf{r}}\big)_k,
 \nonumber\\
 \Phi_{\mathbf{1}}&=-\Phi^{0^+}_0+\hat{\mathbf{r}}\cdot\mathbf{\Phi}^{1^-}_1,
 &
 \Phi_{i\gamma_k\gamma_5}&=\Phi^{1^+}_{k,0}-i\,\Phi^{0^-}_1\hat r_k-i\big(\mathbf{\Phi}^{1^-}_1\times\hat{\mathbf{r}}\big)_k ,
 \label{eq:52}
\end{align}
where $\mathbf{\Phi}^{1^\pm}_\ell$ denotes the three-dimensional vector
with the components $\Phi^{1^\pm}_{k,\ell}$.

In Eq.~\eqref{eq:52}, the doublet fields $\mathbf{\Phi}^{(0)}_-$ and
$\mathbf{\Phi}^{(1)}_+$ appear in the auxiliary fields with
$\eta_\Gamma=-1$, whereas $\mathbf{\Phi}^{(0)}_+$ and
$\mathbf{\Phi}^{(1)}_-$ appear in those with $\eta_\Gamma=+1$. The
parity $\eta_\Gamma(-1)^\ell$ is therefore negative for
$\mathbf{\Phi}^{(\ell)}_-$ and positive for
$\mathbf{\Phi}^{(\ell)}_+$, which carry the quantum numbers of the
doublets $(0^-,1^-)$ and $(0^+,1^+)$, respectively. Since the
quadratic action in Eq.~\eqref{eq:45} conserves the parity but not
$\ell$, it couples the doublet field $\mathbf{\Phi}^{(0)}_X$ only to
$\mathbf{\Phi}^{(1)}_X$ with the same $X$. 

We now examine whether this interaction binds the heavy and light
quarks. As in Ref.~\cite{Diakonov:1987ty}, we determine the energy of
the lowest heavy--light state from the correlation function of a
current with its quantum numbers at large Euclidean time. For the
doublet $(0^-,1^-)$, we take the local current
$J_P(x)=\mathcal{J}_{\gamma_5}(x,x)$. At leading order in $1/N_c$, its
correlation function is given by the sum of the heavy--light ladder
diagrams generated by Eq.~\eqref{eq:45}
\begin{align}
G(P_4)
={}&\int d^4x\,e^{-iP_4x_4}\big\langle J_P(x)\,\bar J_P(0)\big\rangle
=-\bar{\mathbf{s}}^T\,\Pi(P_4)
\big[1-g_0\mathbb{W}\,\Pi(P_4)\big]^{-1}\mathbf{s},
\nonumber\\
C(\tau)={}& \int\frac{dP_4}{2\pi}\,e^{iP_4\tau}\,G(P_4),
\label{eq:CX}
\end{align}
where $P_4$ denotes the real Euclidean energy measured from
$m_Q+\Delta M_Q$, and $\mathbf{s}=\bar{\mathbf{s}}=(1,0)$ contain the
components of $J_P$ and $\bar J_P$ with $\ell=0$ and $1$ in the channel
of the field $\Phi^{0^-}_\ell$ in Eq.~\eqref{eq:52}.
The partial-wave form of Eq.~\eqref{eq:CX} and the dependence of
$\mathbb{W}$ on the frequency of the heavy quark are given in
Appendix~\ref{app:3}. A bound
state with the energy $\bar\omega_H$ dominates $C(\tau)$ at large
$\tau$ as $Z_H\,e^{-\bar\omega_H\tau}$, in the same way as the quark
propagator in a static field decreases as $e^{-E_{\mathrm{level}}T}$
in Ref.~\cite{Diakonov:1987ty}. The effective energy
$m_{\mathrm{eff}}(\tau)=-\partial_\tau\ln C(\tau)$ then approaches the
constant $\bar\omega_H$. With the
kernel $\mathbb{W}$ at zero frequency of the heavy quark, the slope of
$-\ln C(\tau)$ fitted on the intervals $1.5<\tau<2.5$~fm,
$2.5<\tau<3.5$~fm and $3.5<\tau<4.5$~fm increases from $0.39$ to
$0.43$ and $0.53$~GeV, and $C(\tau)$ changes sign at
$\tau\simeq5.1$~fm. The correlation function without the interaction
changes sign as well, at $\tau\simeq3.9$~fm, because of the momentum
dependence of the dynamical quark mass $MF^2(k)$. With the full
dependence of $\mathbb{W}$ on the frequency of the heavy quark,
$m_{\mathrm{eff}}(\tau)$ changes by less than $4\%$ for
$0.5<\tau<2.5$~fm. Since $m_{\mathrm{eff}}(\tau)$ shows no plateau, the
interaction does not produce an isolated heavy--light state. For the
doublet $(0^+,1^+)$, the correlation function of the local current
$\mathcal{J}_{\mathbf{1}}(x,x)$ changes sign at $\tau\simeq2.7$~fm,
and $m_{\mathrm{eff}}(\tau)$ increases from $0.55$ to $0.75$~GeV for
$0.5<\tau<1.6$~fm, so that no isolated state appears either.

The main result of this section is the effective chiral action
$S_{\mathrm{eff}}$ in Eq.~\eqref{eq:42}. Its two parts $S_l$ and
$S_{hl}$ have the same form as those derived in
Ref.~\cite{Nowak:1992um} on the basis of chiral symmetry and HQSS.
The parameters of the present action, however, are determined
dynamically from the instanton vacuum, since the average size $\rho$
of the instantons and their density $N/V$ fix the dynamical quark mass
$M$, the mass shift $\Delta M_Q$ of the heavy quark, the kernel
$\mathbb{W}_{AB}$, and the coupling $g_0=M/(4N_c)$. Although
no isolated heavy--light state is produced, Eq.~\eqref{eq:42} allows us
to evaluate the instanton contribution to the chromomagnetic
parameter $\lambda_2$ from Euclidean correlation functions, which
will be done in Sec.~\ref{sec:5} after the effective gluon operators
are constructed in Sec.~\ref{sec:4}.
\section{Effective gluon operators for heavy--light systems}
\label{sec:4}
In the present work, we restrict ourselves to the chromomagnetic
parameter $\lambda_2$ and construct the effective operator required
for its evaluation, following Refs.~\cite{Diakonov:1995qy,
  Balla:1997hf}. A more elaborate method will be presented in a
forthcoming work, together with a detailed discussion of the effective
gluon operators for heavy--light systems.
At order $1/m_Q$, the HQET Lagrangian contains the kinetic operator
$O_{\mathrm{kin}}=\bar h_v(iD_\perp)^2h_v$ and the chromomagnetic
operator $O_{\mathrm{mag}}=\frac{g}{2}\bar
h_v\sigma_{\mu\nu}G^{\mu\nu}h_v$~\cite{Neubert:1993mb, Falk:1992wt,
  Manohar:2000dt}. Here, the operators are written in Minkowski space
with $\sigma_{\mu\nu}=\frac{i}{2}[\gamma_\mu,\gamma_\nu]$ and the
coupling $g$, which is otherwise absorbed into the gluon field. The
parameter $\lambda_2$ is defined by the forward
matrix element of $O_{\mathrm{mag}}$ in a heavy meson, whereas that of
$O_{\mathrm{kin}}$ defines $\lambda_1$~\cite{Falk:1992wt}. The
chromomagnetic operator belongs to the quark--gluon mixed operators of
the form $\bar h\,\Gamma\,\mathcal{F}[A]\,h$, in which a functional
$\mathcal{F}[A]$ of the gluon field is placed between the heavy-quark
fields.

In Euclidean space, the operators of this form are written as
\begin{align}
\mathcal{O}_{\mathcal{F}}(x)=h^\dagger(x)\,\Gamma\,\mathcal{F}[A](x)\,h(x),
\label{eq:53}
\end{align}
where $\Gamma$ denotes a Dirac matrix acting on the spin of the heavy
quark. The functional $\mathcal{F}[A]$ is assumed to vanish for $A=0$
and to transform under a color rotation $U$ as
$\mathcal{F}[UAU^\dagger]=U\,\mathcal{F}[A]\,U^\dagger$. Since the
covariant derivatives in the kinetic operator $O_{\mathrm{kin}}$ act
on the heavy-quark field, this operator is not of the form of
Eq.~\eqref{eq:53} and is not considered in the present work.

We first evaluate the correlation function of the operator
$\mathcal{O}_{\mathcal{F}}(x)$ with the heavy-quark fields $h(y)$ and
$h^\dagger(y')$ in a fixed gluon field $A$. The propagator of the heavy
quark in this field is given by
$\langle h(x)h^\dagger(y)\rangle_A=i\,w_A(x,y)$, where $w_A$ denotes
$(\partial_4-iA_4)^{-1}$. Contracting $h(y)$ and $h^\dagger(y')$ with
the fields in $\mathcal{O}_{\mathcal{F}}(x)$, we obtain the correlation
function as
\begin{align}
\langle h(y)\,\mathcal{O}_{\mathcal{F}}(x)\,h^\dagger(y')\rangle_A
={}&-\,w_A(y,x)\,\Gamma\mathcal{F}[A](x)\,w_A(x,y')
\nonumber\\
={}&-\,\delta^{(3)}(\mathbf{y}-\mathbf{x})\,
     \delta^{(3)}(\mathbf{x}-\mathbf{y}')\,
     \theta(y_4-x_4)\,\theta(x_4-y'_4)
\nonumber\\
&\times\mathrm{P}\exp\Big[i\int_{x_4}^{y_4}d\tau\,
  A_4(\mathbf{x},\tau)\Big]\,\Gamma\mathcal{F}[A](\mathbf{x},x_4)\,
  \mathrm{P}\exp\Big[i\int_{y'_4}^{x_4}d\tau\,A_4(\mathbf{x},\tau)\Big],
\label{eq:54}
\end{align}
where $\mathrm{P}$ denotes the path ordering.
We now insert the gluon field of the instanton vacuum in
Eq.~\eqref{eq:1} into Eq.~\eqref{eq:54}. Since the instantons and
antiinstantons are dilute and the functional $\mathcal{F}[A]$ vanishes
for $A=0$, it is approximated by the sum of their individual
contributions, $\mathcal{F}[A]\simeq\sum_I\mathcal{F}[A_I]$, where the
index $I$ runs over all of them. The terms that contain two or more of
the fields $A_I$ are suppressed by additional powers of the density
$N/V$. At the position $\mathbf{x}$ of the heavy quark, the field
$A_{I4}$ differs appreciably from zero only in a time interval of the
order of $\max(|\mathbf{x}-\mathbf{z}_I|,\rho)$ around the time
$z_{I4}$. Since the intervals that belong to different $I$ overlap
with a probability proportional to $N/V$, we neglect this overlap. The
path-ordered exponentials in Eq.~\eqref{eq:54} are then factorized
into products of the exponentials for the single fields $A_{I4}$,
which are ordered in time. Consequently, the color of the heavy quark
is rotated in each interval by one instanton or antiinstanton only.

We consider the contribution $\mathcal{F}[A_I](x)$ of a single
instanton or antiinstanton $I$ to the functional in
Eq.~\eqref{eq:54}. Since $\mathcal{F}[A_I](x)$ is appreciable only
when the time $x_4$ lies in the interval of $I$, the field $A_{I4}$
acts on the heavy quark at the end of the propagation in $w_A(x,y')$
and at its beginning in $w_A(y,x)$. These propagators are therefore
factorized as
\begin{align}
w_A(x,y')&\simeq\big[w_I\,\partial_4\,w_{A-A_I}\big](x,y'),
\qquad
w_A(y,x)\simeq\big[w_{A-A_I}\,\partial_4\,w_I\big](y,x),
\label{eq:55}
\end{align}
where $w_I$ denotes $(\partial_4-iA_{I4})^{-1}$, and $w_{A-A_I}$ stands
for the propagator in the fields of all the other instantons and
antiinstantons. The derivative $\partial_4$, which is the inverse of
the free propagator, compensates for the free propagation contained in
both $w_I$ and $w_{A-A_I}$.

Substituting Eq.~\eqref{eq:55} into Eq.~\eqref{eq:54}, we express the
correlation function as
$-\big[w_{A-A_I}\,\mathcal{V}_I(x)\,w_{A-A_I}\big](y,y')$, where the
vertex $\mathcal{V}_I=\partial_4w_I\,\Gamma\mathcal{F}[A_I]\,
w_I\partial_4$ depends only on the field of $I$. Using the relations
$\partial_4w_I=1+\partial_4(w_I-\partial_4^{-1})$ and
$w_I\partial_4=1+(w_I-\partial_4^{-1})\partial_4$, we decompose this
vertex as
\begin{align}
\mathcal{V}_I=\mathcal{F}[A_I]+\partial_4(w_I-\partial_4^{-1})
  \mathcal{F}[A_I]+\mathcal{F}[A_I](w_I-\partial_4^{-1}) \partial_4 +
  \partial_4(w_I-\partial_4^{-1})
  \mathcal{F}[A_I](w_I-\partial_4^{-1})\partial_4 ,
\label{eq:56}
\end{align}
where the matrix $\Gamma$ in front of $\mathcal{F}[A_I]$ is
suppressed. In the first term, the heavy quark is not scattered by
$I$. The second and third terms contain its scattering after and
before the time $x_4$, respectively, and the fourth term contains
both. All four terms are of the same order in the density $N/V$ and in
$N_c$. The integral of the vertex over the times $u_4$ and $u_4'$ of
the heavy quark is given by
\begin{align}
\int du_4\,du_4'\,\langle u_4|\mathcal{V}_I(x)|u_4'\rangle =
  \mathcal{U}_I(\infty,x_4)\,\Gamma \mathcal{F}[A_I](x)\,
  \mathcal{U}_I(x_4,-\infty),
\label{eq:57}
\end{align}
where $\mathcal{U}_I(t,t')$ denotes the path-ordered exponential of
the field $A_{I4}$ from the time $t'$ to $t$. As shown in
Appendix~\ref{app:2}, $\mathcal{U}_I(\infty,-\infty)$ rotates the
color of the heavy quark by the angle $\Delta(r)$, which approaches
$\pi$ when the distance $r$ between the heavy quark and the center of
$I$ decreases to zero. Since this rotation is not small, the last
three terms of Eq.~\eqref{eq:56} are comparable to the first one and
must be kept.

In the vertex $\mathcal{V}_I$, the field of the same $I$ acts on the
heavy quark before and after the time $x_4$. A vertex with different
propagators on the two sides, such as
$\partial_4w_K\,\Gamma\mathcal{F}[A_I]\,w_I\partial_4$ with $K\neq I$,
violates the Ward identity at zero recoil, because the heavy-quark
number operator $h^\dagger h$ taken in place of
$\mathcal{O}_{\mathcal{F}}$ is multiplied by the same propagator $w_I$
on both sides.

The other instantons and antiinstantons in $w_{A-A_I}$ are averaged
together with the light quarks in the same way as in
Eqs.~\eqref{eq:6}--\eqref{eq:8} for the heavy-quark propagator. The
vertex $\mathcal{V}_I$ then appears between the kernels
$\partial_4(w_{\mathcal{Q}}-\partial_4^{-1})\partial_4$ of
Eq.~\eqref{eq:7} as an additional vertex of a single instanton or
antiinstanton. Since $I$ is contained in this vertex, the
exponentiation that leads to Eq.~\eqref{eq:8} involves $N_\pm-1$
instead of $N_\pm$ instantons or antiinstantons of the same kind as
$I$, which changes the saddle point of $\lambda_\pm$. This change
affects the result only by a term proportional to the vacuum
expectation value of the operator~\cite{Balla:1997hf}, which vanishes
for $\mathcal{O}_{\mathcal{F}}$ in the absence of sources of the heavy
quark. We therefore use the same saddle-point value $M$ as in
Eq.~\eqref{eq:23}. Omitting the details of the derivation, we give
the resulting effective operator as
\begin{align}
\mathcal{O}^{\mathrm{eff}}_{\mathcal{F}}(x)
=\frac{1}{N_c}\sum_{\pm}\int d^4z\,
\Bigg\{&
\frac{N_\pm}{V}\,\mathcal{H}^{\mathcal{F}}_\pm
+iM\,\mathrm{tr}_f\left[U_\pm\,\delta J_\pm\right]
\mathcal{H}^{\mathcal{F}}_\pm
\nonumber\\
&+iM\,\mathrm{tr}_f\left[U_\pm\,J^a_\pm\right]
\mathcal{H}^{\mathcal{F},a}_\pm
+\frac{iM}{4}\,
\mathrm{tr}_f\left[U_\pm\,J^a_{\pm,\mu\nu}\right]
i\eta^{\mp}_{k\mu\nu}\,
\mathcal{H}^{\mathcal{F},a}_{\pm,k}
\Bigg\},
\label{eq:58}
\end{align}
where the kernels and the heavy-quark bilinears are defined as
\begin{align}
W^{\mathcal{F}}_{\pm,(k)}(u,u';x,z)
&=\delta^{(3)}(\mathbf{u}-\mathbf{x})\,
\delta^{(3)}(\mathbf{u}'-\mathbf{x})\,
\mathrm{tr}_2\Big[(\tau_k)\,
\langle u_4|\partial_4w^{(0)}_\pm|x_4\rangle\,
\mathcal{F}^{(0)}_\pm(x-z)\,
\langle x_4|w^{(0)}_\pm\partial_4|u_4'\rangle\Big],
\nonumber\\
\mathcal{H}^{\mathcal{F}(a)}_{\pm,(k)}(x,z)
&=\int d^4u\,d^4u'\,h^\dagger(u)\,\Gamma\,
W^{\mathcal{F}}_{\pm,(k)}(u,u';x,z)
\left(\frac{\lambda^a}{2}\right)h(u').
\label{eq:59}
\end{align}
Here, $w^{(0)}_\pm$ and $\mathcal{F}^{(0)}_\pm$ denote the propagator
and the functional in the field of the instanton or antiinstanton that
is located at $z$ and embedded in the $\mathrm{SU}(2)$ subgroup of
$\mathrm{SU}(N_c)$ in the singular gauge, respectively.

Equation~\eqref{eq:58} consists of the same four terms as the
heavy--light interaction in Eq.~\eqref{eq:23}, in which the kernels
of Eq.~\eqref{eq:13} are replaced by those of Eq.~\eqref{eq:59}. The
first term contains no light-quark field and corresponds to the
self-energy of the heavy quark in Eq.~\eqref{eq:21}. The second term
contains the fluctuation $\delta J_\pm$ of the color-singlet currents
and is suppressed by $1/N_c$ relative to the third and fourth ones,
for the same reason as the color-singlet part in Eq.~\eqref{eq:36}.
The operator $\mathcal{O}_{\mathcal{F}}$ affects Eq.~\eqref{eq:58}
only by the matrix $\Gamma$ and by the traces in Eq.~\eqref{eq:59},
which are evaluated in Appendix~\ref{app:2}.

We introduce the currents
$J_H=\psi^\dagger F(-i\overleftarrow{\partial})\Gamma_Hh$ and
$\bar J_H=h^\dagger\bar\Gamma_HF(i\overrightarrow{\partial})\psi$ for
the heavy meson $H$, where the Dirac matrices $\Gamma_H$ and
$\bar\Gamma_H$ are chosen according to its quantum numbers. The
correlation function of these currents with the operator
$\mathcal{O}_{\mathcal{F}}$ is expressed by the effective operator as
\begin{align}
\big\langle J_H(y)\,\mathcal{O}_{\mathcal{F}}(x)\,
\bar J_H(y')\big\rangle_{\mathrm{ens}}
=\big\langle J_H(y)\,\mathcal{O}^{\mathrm{eff}}_{\mathcal{F}}(x)\,
\bar J_H(y')\big\rangle_{\mathrm{eff}},
\label{eq:60}
\end{align}
where the subscripts ens and eff denote the average over the
instanton ensemble and that with the effective chiral action in
Eq.~\eqref{eq:42}, respectively. The right-hand side contains only the
connected part, since the vacuum expectation value of
$\mathcal{O}^{\mathrm{eff}}_{\mathcal{F}}$ vanishes like that of
$\mathcal{O}_{\mathcal{F}}$. Equation~\eqref{eq:60} is valid for a
single operator $\mathcal{O}_{\mathcal{F}}$ and to first order in the
density $N/V$.

The flavor traces in Eq.~\eqref{eq:58} are expressed in terms of the
dynamical quark fields in Eq.~\eqref{eq:28} as
\begin{align}
\mathrm{tr}_f\big[U_\pm J^{(a)}_{\pm(\mu\nu)}\big]
=\chi^\dagger F(-i\overleftarrow D^\chi)
\left(\frac{\lambda^a}{2}\right)(\sigma_{\mu\nu})\gamma_\pm
F(i\overrightarrow D^\chi)\chi .
\label{eq:61}
\end{align}
In contrast to Eq.~\eqref{eq:35}, the contributions of the instantons
and antiinstantons are not combined here, because the relations
$W_+=W_-$ and $W_{+,k}=-W_{-,k}$ hold only for the kernels in
Eq.~\eqref{eq:13}. The relation between $W^{\mathcal{F}}_+$ and
$W^{\mathcal{F}}_-$ depends on the parity of the operator
$\mathcal{O}_{\mathcal{F}}$. We rearrange the color and Dirac indices
of the color-exchange part of Eq.~\eqref{eq:58} by the Fierz
identities, as in the derivation of Eq.~\eqref{eq:38}. At leading
order in $1/N_c$, this part of the effective operator is written as
\begin{align}
\mathcal{O}^{\mathrm{eff}}_{\mathcal{F},\mathrm{ex}}(x)
={}&-\frac{iM}{4N_c}\sum_{\pm}
\sum_{\Gamma'\in\mathcal{B}_{\mathrm{static}}}
\int d^4z\,d^4u\,d^4u'\,
\big[h^\dagger(u)\,\Gamma\Gamma'
F(i\overrightarrow D^\chi)\chi(z)\big]
\nonumber\\
&\times
\big[\chi^\dagger(z)F(-i\overleftarrow D^\chi)\,
\mathbb{A}^{\mathcal{F}}_\pm(u,u';x,z)\,\Gamma'h(u')\big],
\label{eq:62}
\end{align}
where the matrix $\mathbb{A}^{\mathcal{F}}_\pm$ acts on the Dirac
index of the light quark and is defined as
\begin{align}
\mathbb{A}^{\mathcal{F}}_\pm
=\gamma_\pm\,W^{\mathcal{F}}_\pm
+\frac14\,i\eta^{\mp}_{k\alpha\beta}\,
\sigma_{\alpha\beta}\gamma_\pm\,W^{\mathcal{F}}_{\pm,k}.
\label{eq:63}
\end{align}
Equation~\eqref{eq:62} has the same structure as the color-exchange
interaction in Eq.~\eqref{eq:38}. It is invariant under the chiral
transformation $\chi\to g\chi$, because the functional
$\mathcal{F}[A]$ and the heavy-quark field are flavor singlets. The
chiral field $U$ appears only in the covariant derivatives $D^\chi$
of the form factors.

We check the effective operator in Eq.~\eqref{eq:58} by the equation
of motion of the heavy quark, which requires that the forward matrix
elements of the operator $\int d^4x\,\bar h\,iv\!\cdot\!D\,h$ in
heavy-meson states vanish~\cite{Politzer:1980me, Falk:1993dh}. In
Euclidean space, this operator is written as $K_h+G_h$, where
$K_h=\int d^4x\,h^\dagger i\partial_4h$ contains no gluon field, and
$G_h=\int d^4x\,h^\dagger A_4h$ has the form of Eq.~\eqref{eq:53}
with $\Gamma=\mathbf{1}$ and $\mathcal{F}=A_4$. Since the heavy-quark
fields in a fixed gluon field are weighted by $\exp(K_h+G_h)$, the
correlation function of $K_h+G_h$ with $h(y)$ and $h^\dagger(y')$ is
equal to the propagator up to the sign. The same relation is required
in the effective theory. These two relations are written as
\begin{align}
\big\langle h(y)\,(K_h+G_h)\,h^\dagger(y')\big\rangle_A
=-i\,w_A(y,y'),
\qquad
\big\langle h(y)\,\big(K_h^{\mathrm{eff}}+G_h^{\mathrm{eff}}\big)\,
h^\dagger(y')\big\rangle_h
=-i\,\bar w(y,y'),
\label{eq:64}
\end{align}
where $K_h^{\mathrm{eff}}$ and $G_h^{\mathrm{eff}}$ denote the
effective operators, and the subscript $h$ stands for the average over
the heavy-quark fields with the exponent of Eq.~\eqref{eq:8}. Since
the right-hand sides contain a single propagator, the operator does
not produce a double pole in the correlation function of the heavy
meson, so that its forward matrix elements vanish. The second relation
of Eq.~\eqref{eq:64} holds when the sum
$K_h^{\mathrm{eff}}+G_h^{\mathrm{eff}}$ is equal to the bilinear form
of the heavy-quark fields in this exponent. Because $G_h$ is the
derivative of $K_h+G_h$ with respect to the coupling of $A_4$ to the
heavy quark, the operator $G_h^{\mathrm{eff}}$ must be the
corresponding derivative of the exponent. The derivative of the kernel
$\partial_4(w_I-\partial_4^{-1})\partial_4$ in Eq.~\eqref{eq:9} is
given by $i\,\partial_4w_I\,A_{I4}\,w_I\partial_4$, which is the
vertex in Eq.~\eqref{eq:56} for $\mathcal{F}=A_4$ multiplied by $i$.
Equation~\eqref{eq:58} with $\Gamma=\mathbf{1}$ and $\mathcal{F}=A_4$
therefore satisfies this condition, whereas a vertex with different
propagators on the two sides does not. The operator
$K_h^{\mathrm{eff}}$ is then given by the remaining part of the
exponent.

In summary, the operator $\mathcal{O}_{\mathcal{F}}$ is represented
in the instanton vacuum by the effective operator in
Eq.~\eqref{eq:58}, in which the functional $\mathcal{F}[A]$ is taken
in the field of a single instanton or antiinstanton. The same
instanton or antiinstanton acts on the heavy quark before and after
the time of the operator and is coupled to the light quarks by the
zero modes. In the next section, we apply the color-exchange part in
Eq.~\eqref{eq:62} to the chromomagnetic operator.

\section{Instanton contribution to the chromomagnetic parameter
  \texorpdfstring{$\lambda_2$}{l2}}
\label{sec:5}

In HQET, the mass $m_H$ of a heavy meson $H$ is expanded in powers of
$1/m_Q$ as~\cite{Falk:1992wt, Neubert:1993mb}
\begin{align}
\label{eq:65}
m_H=m_Q+\bar\Lambda
-\frac{\lambda_1+d_H\,C_{\mathrm{mag}}\,\lambda_2}{2m_Q}
+\mathcal{O}\left(\frac{1}{m_Q^2}\right),
\end{align}
where $\bar\Lambda$ denotes the energy of the light degrees of
freedom in the limit $m_Q\to\infty$, and $C_{\mathrm{mag}}$ stands
for the Wilson coefficient of $O_{\mathrm{mag}}$, which is equal to
unity at tree level. The parameters $\lambda_1$ and $\lambda_2$ are
defined respectively by the expectation values of $O_{\mathrm{kin}}$
and $O_{\mathrm{mag}}$ in the heavy meson at rest as
\begin{align}
\lambda_1=\langle O_{\mathrm{kin}}\rangle_H,\qquad
d_H\,\lambda_2=\langle O_{\mathrm{mag}}\rangle_H .
\label{eq:66}
\end{align}
The coefficient $d_H$ is equal to $3$ for the pseudoscalar meson $P$
and to $-1$ for the vector meson $V$. Equation~\eqref{eq:65}
therefore relates $\lambda_2$ to the mass splitting between these two
mesons as $m_V^2-m_P^2\simeq4\,C_{\mathrm{mag}}\,\lambda_2$. For the
$B$ and $B^*$ mesons, this relation with $C_{\mathrm{mag}}=1$ gives
the value $\lambda_2\simeq0.12$~GeV$^2$ mentioned in
Sec.~\ref{sec:1}.

In Euclidean space, the chromomagnetic operator is written as
$O_{\mathrm{mag}}=-i\,h^\dagger\Sigma_kB_kh$, where
$\Sigma_k=\mathrm{diag}(\sigma_k,\sigma_k)$ and
$B_k=\frac{1}{2}\varepsilon_{ijk}G_{ij}$. It is represented in the
instanton vacuum by the effective operator
$O^{\mathrm{eff}}_{\mathrm{mag}}$, which is given by
Eq.~\eqref{eq:58} with $\Gamma\mathcal{F}=-i\Sigma_kB_k$. The part
of Eq.~\eqref{eq:58} without light-quark fields is proportional to
the direction $\hat{\mathbf{r}}$ of the heavy quark relative to the
center $z$ of the instanton or antiinstanton, as shown in
Appendix~\ref{app:2}. It vanishes when $z$ is integrated over, so
that $O_{\mathrm{mag}}$ does not change the mass shift $\Delta M_Q$.
The color-singlet part is suppressed by $1/N_c$ and is neglected, in
the same way as that of the heavy--light interaction in
Eq.~\eqref{eq:36}. The operator $O^{\mathrm{eff}}_{\mathrm{mag}}$
therefore consists of the color-exchange part in Eq.~\eqref{eq:62}
alone.

The expectation value of $O_{\mathrm{mag}}$ in Eq.~\eqref{eq:66}
determines the shift of the heavy-meson energy when the operator
$\varepsilon\,O_{\mathrm{mag}}$ with a small parameter $\varepsilon$
is added to the HQET Lagrangian. In first-order perturbation theory,
the energy $E_H$ becomes
$E_H(\varepsilon)=E_H-\varepsilon\,d_H\lambda_2$. Since
Eq.~\eqref{eq:62} has the same structure as the color-exchange
interaction in Eq.~\eqref{eq:40}, the operator
$\varepsilon\,O^{\mathrm{eff}}_{\mathrm{mag}}$ changes only the
kernel of this interaction, which is written to first order in
$\varepsilon$ as
\begin{align}
S_{\mathrm{int.\, ex}}(\varepsilon)
=g_0\int_A\int_B\overline{\mathcal{J}}_A
\left(\mathbb{W}+\varepsilon\,\mathbb{W}^{\mathrm{mag}}\right)_{AB}
\mathcal{J}_B .
\label{eq:67}
\end{align}
The chromomagnetic kernel $\mathbb{W}^{\mathrm{mag}}$ is obtained
from Eq.~\eqref{eq:62} as
\begin{align}
\mathbb{W}^{\mathrm{mag}}_{\Gamma xz;\Gamma'yz'}
=\delta^{(4)}(z-z')
\sum_{\Gamma''\in\mathcal{B}_{\mathrm{static}}}
\mathcal{E}^k_{\Gamma\Gamma''}
\Big[\sum_{\pm}\int d^4x'\,
\mathbb{A}^{B_k}_\pm(x,y;x',z)\Big]_{\Gamma'\Gamma''},
\label{eq:68}
\end{align}
where the coefficients $\mathcal{E}^k_{\Gamma\Gamma''}$ are defined
by the expansion $P_+\Sigma_k\Gamma''
=\sum_\Gamma\mathcal{E}^k_{\Gamma\Gamma''}P_+\Gamma$ in the static
basis. The brackets denote the coefficients of the matrix
$\mathbb{A}^{B_k}_\pm$ in Eq.~\eqref{eq:63} in this basis, which are
defined by $X\Gamma''P_+
=\sum_{\Gamma'}[X]_{\Gamma'\Gamma''}\Gamma'P_+$ in the same way as
$\mathcal{C}^k$ in Eq.~\eqref{eq:39}.

The kernel $\mathbb{W}^{\mathrm{mag}}$ is evaluated at zero frequency
of the heavy quark in Appendix~\ref{app:2}. The result is the product
of the heavy-quark spin matrix $\Sigma_k$ and
$-i\gamma_5\,\partial_k\mathcal{V}$, where $\mathcal{V}$ denotes the
light-quark matrix of $\mathbb{W}$ in Eq.~\eqref{eq:B7}. The
derivative $\partial_k$ arises from the self-duality condition
$B_k=\pm G_{k4}$, which leads to the gradient of the Wilson line of
the heavy quark, as given in Eq.~\eqref{eq:B9}.

The energy $E_H(\varepsilon)$ is extracted from the Euclidean
correlation function of the heavy-meson currents $J_H$ and $\bar J_H$
introduced in Sec.~\ref{sec:4}. We denote by $C(\tau;\varepsilon)$
this correlation function at the time separation $\tau$, which is
integrated over the spatial position and evaluated with the
interaction in Eq.~\eqref{eq:67}. We abbreviate $C(\tau;0)$ as
$C(\tau)$ and define $C_3(\tau)=\partial_\varepsilon
C(\tau;\varepsilon)|_{\varepsilon=0}$, which is the correlation
function with the operator $O_{\mathrm{mag}}$ integrated over space
and time. If the heavy meson $H$ dominates $C(\tau;\varepsilon)$ at
large $\tau$, this function is proportional to
$\exp[-E_H(\varepsilon)\tau]$, and the ratio of $C_3$ to $C$
increases linearly with $\tau$ as
\begin{align}
\frac{C_3(\tau)}{C(\tau)}\;\xrightarrow{\;\tau\to\infty\;}\;
\mathrm{const}+\tau\,d_H\lambda_2 ,
\label{eq:69}
\end{align}
where the constant arises from the dependence of the residue of
$C(\tau;\varepsilon)$ on $\varepsilon$.
Ths instanton contribution to $d_H\lambda_2$ is then obtained as 
\begin{align}
d_H\lambda_2^{\mathrm{inst}}
=\frac{\int_0^\infty d\tau\,C_3(\tau)}
{\int_0^\infty d\tau\,\tau\,C(\tau)}.
\label{eq:70}
\end{align}
Equation~\eqref{eq:70} is the slope of
the ratio $C_3/C$ averaged over $\tau$ with the weight
$\int_\tau^\infty d\tau'\,C(\tau')$, apart from a boundary term at
$\tau=0$. For a single state with $C(\tau;\varepsilon)
=Z(\varepsilon)\exp[-\bar\omega_H(\varepsilon)\tau]$, where
$\bar\omega_H$ denotes its energy measured from $m_Q+\Delta M_Q$, it
yields $d_H\lambda_2+\bar\omega_H\,\partial_\varepsilon Z/Z$. The
correction $\bar\omega_H\,\partial_\varepsilon Z/Z$ depends on the
current and vanishes for a state at the reference energy $m_Q+\Delta
M_Q$. 

We evaluate Eq.~\eqref{eq:70} for $U=1$ for the lowest state $0^-$
with the interpolating current with both quarks at the same point and
carries the quantum numbers of the pseudoscalar member of the doublet
$(0^-,1^-)$. Since the interaction in Eq.~\mbox{\eqref{eq:67}} is bilinear
in $\overline{\mathcal{J}}_A$ and $\mathcal{J}_B$, the correlation
function of $J_P$ and its conjugate $\bar J_P$ is given by the sum of
the ladder diagrams, in which the polarization operator $\Pi$ in
Eq.~\mbox{\eqref{eq:46}} alternates with the kernel. Its Fourier transform
with respect to the time is expressed as $J_P$ in
Eq.~\eqref{eq:CX}. With the interaction in Eq.~\eqref{eq:67}, its
correlation function is obtained from Eq.~\eqref{eq:CX} by the
replacement
$\mathbb{W}\to\mathbb{W}+\varepsilon\mathbb{W}^{\mathrm{mag}}$ 
\begin{align}
G(P_4;\varepsilon)
&=\int d^4x\,e^{-iP_4x_4}
\big\langle J_P(x)\,\bar J_P(0)\big\rangle_\varepsilon
\nonumber\\
&=\boldsymbol-\bar{\mathbf{s}}^T\,\Pi(P_4)
\Big[1-g_0\big(\mathbb{W}
+\varepsilon\mathbb{W}^{\mathrm{mag}}\big)\Pi(P_4)\Big]^{-1}
\mathbf{s} ,
\label{eq:71}
\end{align}
where the subscript $\varepsilon$ indicates the average with the
interaction in Eq.~\eqref{eq:67}. 

The function $G(P_4;\varepsilon)$ is related to the correlation
function in the time $\tau$ by $G(P_4;\varepsilon)=\int_0^\infty
d\tau\,e^{-iP_4\tau}C(\tau;\varepsilon)$, which gives
$\partial_\varepsilon G=\int_0^\infty d\tau\,C_3(\tau)$ and
$i\partial_{P_4}G=\int_0^\infty d\tau\,\tau\,C(\tau)$ at $P_4=0$ and
$\varepsilon=0$. The instanton contribution in Eq.~\eqref{eq:70} is
therefore expressed as
\begin{align}
d_H\,\lambda_2^{\mathrm{inst}}
=\frac{\partial_\varepsilon G(P_4;\varepsilon)}
{i\,\partial_{P_4}G(P_4;0)}\bigg|_{P_4=0,\ \varepsilon=0} ,
\label{eq:72}
\end{align}
with $d_H=3$ for the current $J_P$. The denominator normalizes
Eq.~\eqref{eq:72} to the heavy-quark number. When $O_{\mathrm{mag}}$
is replaced by the heavy-quark number operator $h^\dagger h$, the
relation $C_3(\tau)=\tau\,C(\tau)$ holds, and the ratio is equal to
unity. We evaluate Eq.~\eqref{eq:71} with the kernels $\mathbb{W}$
and $\mathbb{W}^{\mathrm{mag}}$ at zero frequency of the heavy quark,
which are given by Eqs.~\eqref{eq:B7} and \eqref{eq:B10},
respectively, in the partial-wave form of Appendix~\ref{app:3}. The
dependence of $\mathbb{W}$ on the frequency changes 
$\lambda_2^{\mathrm{inst}}$ by less than $1\%$, whereas the
dependence of $\mathbb{W}^{\mathrm{mag}}$ on the frequency is not
included.

\begin{table}[htb]
\caption{Instanton contribution to the chromomagnetic parameter
  $\lambda_2$ obtained in the present work, compared with the values
  of $\lambda_2$ determined from the $B^*$--$B$ mass splitting, in
  lattice QCD, from QCD sum rules, and in quark models.}
\label{tab:1}
\begin{ruledtabular}
\begin{tabular}{llc}
Approach & Ref. & $\lambda_2$ (GeV$^2$) \\
\hline
Present work & & 0.0161 \\
\hline
$B^*$--$B$ mass splitting
& \cite{ParticleDataGroup:2024cfk} & 0.12\footnotemark[1] \\
Lattice QCD, quenched, static heavy quark
& \cite{Gimenez:1996av} & 0.070(15) \\
Lattice QCD, quenched, NRQCD
& \cite{JLQCD:2003chf} & 0.094(19) \\
Lattice QCD, $N_f=2$, HQET at order $1/m_b$
& \cite{Bernardoni:2015nqa} & 0.111(14)\footnotemark[1] \\
Lattice QCD, $N_f=2+1+1$
& \cite{Gambino:2017vkx} & 0.084(8)\footnotemark[2] \\
QCD sum rules
& \cite{Ball:1993xv} & 0.115(35)\footnotemark[1] \\
QCD sum rules
& \cite{Neubert:1996wm} & 0.15(3) \\
Relativistic quark model
& \cite{Ebert:1997nk} & 0.112 \\
Constituent quark model
& \cite{Simula:1997ey} & 0.149 \\
\end{tabular}
\end{ruledtabular}
\footnotetext[1]{Obtained from the mass splitting,
  $\lambda_2=(m_{B^*}^2-m_B^2)/4$.}
\footnotetext[2]{Converted from $\mu_G^2(m_b)$ with
  $\mu_G^2=3\lambda_2$.}
\end{table}
For the phenomenological values of $\rho$ and $R$, the
instanton contribution to $\lambda_2$ is obtained
as $\lambda_2^{\mathrm{inst}} = 0.0161$~GeV$^2$.

Table~\ref{tab:1} compares this result with the values of $\lambda_2$
determined in other approaches. The lattice QCD calculations, the QCD
sum rules, and the quark models listed there yield $\lambda_2$
between $0.07$ and $0.15$~GeV$^2$, a range that includes the
empirical value $\lambda_2\simeq0.12$~GeV$^2$. The comparison is made
at tree level in $C_{\mathrm{mag}}$, since the dependence of
$\lambda_2$ on the scale $\mu$ caused by
$C_{\mathrm{mag}}(\mu)$~\cite{Neubert:1993mb} lies beyond the
accuracy of the present estimate, for which the natural scale is
$\mu\sim1/\rho$. The instantons thus contribute to the empirical
value by about $13\%$.

\section{Summary and conclusions}
\label{sec:6}

In the present work, we investigated the interaction between a static
heavy quark and $N_f$ massless light flavors in the QCD instanton
vacuum at leading order in $1/N_c$. We averaged the zero-mode
vertices of the light quarks and the heavy-quark propagator over the
color orientations of the instantons. The resulting nonlocal
interaction couples the heavy quark to the 't~Hooft determinant of
the light flavors and to its cofactors. At the saddle point, it
consists of the self-energy of the heavy quark, the color-singlet
coupling to the fluctuation of the light-quark currents, and the
color-exchange interaction, as given in Eq.~\eqref{eq:23}. Its
strength is fixed by the dynamical quark mass $M$ and the form factor
$F(k)$ of the zero modes, both of which are determined in the
light-quark sector. The heavy--light interaction therefore contains
no adjustable parameter.

We then expressed this interaction in terms of the dynamical quark
fields, for which the chiral
$\mathrm{SU}(N_f)_L\times\mathrm{SU}(N_f)_R$ symmetry is manifest.
Since the color-singlet coupling is suppressed by $1/N_c$, we kept
only the color-exchange interaction with the coupling $g_0=M/(4N_c)$.
We bosonized it with bilocal auxiliary fields and obtained the
effective chiral action in Eq.~\eqref{eq:42}. This action is
invariant under the chiral transformation, the rotation of the
heavy-quark spin, and parity. Its two parts $S_l$ and $S_{hl}$ have
the same form as those derived in Ref.~\cite{Nowak:1992um} on the
basis of chiral symmetry and heavy-quark spin symmetry, whereas the
parameters of the present action are determined dynamically from the
instanton vacuum. The auxiliary fields with $j=\frac12$ form the
doublets $(0^-,1^-)$ and $(0^+,1^+)$, where $j$ denotes the angular
momentum of the light degrees of freedom. The members of each doublet
are degenerate because of heavy-quark spin symmetry. 
The color-exchange interaction alone, however, does not produce an
isolated heavy--light state in these doublets. 

We also constructed the effective operators for the quark--gluon
mixed operators $h^\dagger\Gamma\mathcal{F}[A]h$, following the
method of Refs.~\cite{Diakonov:1995qy, Balla:1997hf}. Such an
operator is represented in the instanton vacuum by the effective
operator in Eq.~\eqref{eq:58}, in which the functional
$\mathcal{F}[A]$ is taken in the field of a single instanton or
antiinstanton. The same instanton or antiinstanton acts on the heavy
quark before and after the time of the operator and is coupled to the
light quarks by the zero modes. Equation~\eqref{eq:58} consists of
the same four terms as the heavy--light interaction in
Eq.~\eqref{eq:23} and is consistent with the equation of motion of
the heavy quark.

We applied Eq.~\eqref{eq:58} to the chromomagnetic operator and
evaluated the instanton contribution to the parameter $\lambda_2$.
Because of the self-duality condition $B_k=\pm G_{k4}$, the
chromomagnetic kernel is determined by the gradient of the kernel
$\mathbb{W}$ of the heavy--light interaction. This interaction does
not bind a heavy meson. We therefore defined the instanton
contribution $\lambda_2^{\mathrm{inst}}$ by the ratio of the
Euclidean correlation functions in Eq.~\eqref{eq:70}, which requires
no bound state. 
For the phenomenological values of the size and separation of the
instantons, we obtained
$\lambda_2^{\mathrm{inst}}=0.0161$~GeV$^2$. The instanton effects thus
contribute to the empirical value 
$\lambda_2\simeq0.12$~GeV$^2$ by about $13\%$. 

Since the heavy and light quarks are not bound by the heavy--light
interaction from the instanton vacuum alone, heavy mesons cannot be
described within the present framework. We therefore need to seek a
formalism beyond this work. We will also extend the method of
Refs.~\cite{Diakonov:1995qy, Balla:1997hf} and discuss the effective
gluon operators for heavy--light systems in detail elsewhere.

\begin{acknowledgments}
We are grateful to June-Young Kim for fruitful discussions.
H.-Ch.~K. expresses his gratitude to Xian-Wei Kang for the
hospitality during his visit to Beijing Normal University, where part
of the present work was carried out. The present work was supported
by the National Research Foundation of Korea (NRF) grants funded by
the Korean government under Grant No.~RS-2025-00513982 (H.-Ch.~K. and 
N.~R.) and Grant No.~RS-2025-02634319 (K.-H.~H.).
\end{acknowledgments}

\appendix
\section{Color-orientation average and the
  \texorpdfstring{$N_f=2$}{Nf=2} interaction}
\label{app:1}
The integral of $m$ pairs of the matrices $U$ and $U^\dagger$ over
the color orientation is given at leading order in $1/N_c$
by~\cite{Chernyshev:1995gj}
\begin{align}
\label{eq:A1}
\int dU \prod_{n=1}^{m} U^{a_n}{}_{d_n} U^{\dagger c_n}{}_{b_n}
=\frac{1}{N_c^m}\sum_{\sigma\in S_m}\prod_{n=1}^{m}
\delta^{a_n}{}_{b_{\sigma(n)}}\delta^{c_{\sigma(n)}}{}_{d_n}
+\mathcal{O}\left(\frac{1}{N_c^{m+1}}\right),
\end{align}
where $\sigma$ runs over the $m!$ permutations of the symmetric group
$S_m$.

We show for $N_f=2$ how these permutations generate the interaction
in Eq.~\eqref{eq:15}. In this case, the integrand contains three
pairs. We label the pair of the heavy quark by $0$ and those of the
two light flavors by $1$ and $2$. The zero-mode vertex of each light
flavor in Eq.~\eqref{eq:3} contains the $\mathrm{SU}(2)$ matrix
\begin{align}
\label{eq:A2}
X_r =
\tau^-_{\alpha_r}\tau^+_{\beta_r}
= \delta_{\alpha_r\beta_r}\mathbf{1}_2
+i\eta^-_{k\alpha_r\beta_r}\tau^k,
\qquad r=1,2,
\end{align}
and the heavy quark is represented by the operator
\begin{align}
    \label{eq:A3}
    O_+ = \partial_4\left(w_+-\partial_4^{-1}\right)\partial_4 ,
\end{align}
which appears in Eqs.~\eqref{eq:9} and \eqref{eq:13}. Suppressing the
momentum integrals and the form factors, we write the integrand for
an instanton as
\begin{align}
\label{eq:A4}
\mathcal{I}_+\propto{}& \prod_{r=1}^{2}(\psi_r^\dagger)_{a_r}
\left[\frac18 \gamma_{\alpha_r}\gamma_{\beta_r}\gamma_+\right]
\left(UX_rU^\dagger\right)^{a_r}{}_{b_r}(\psi_r)^{b_r}\,
h^\dagger_{a_0}\left(UO_+U^\dagger\right)^{a_0}{}_{b_0}h^{b_0}.
\end{align}
Equation~\eqref{eq:A1} with $m=3$ gives six terms for the average of
Eq.~\eqref{eq:A4} over $U$, which correspond to the elements of the
group
\begin{align}
S_3=
\left\{
(0)(1)(2),\,
(0)(12),\,
(01)(2),\,
(02)(1),\,
(012),\,
(021)
\right\}
\label{eq:A5}
\end{align}
in the cycle notation.

The first two permutations leave the pair of the heavy quark
unchanged. The trace of $O_+$ over color then yields the kernel $W_+$
in Eq.~\eqref{eq:13}, and the two contractions of the light quarks
are combined into the determinant of the flavor matrix as
\begin{align}
(0)(1)(2)+(0)(12)
\quad\longrightarrow\quad
\det iJ_+\,
h^\dagger W_+h.
\label{eq:A6}
\end{align}
In the remaining four permutations, the color index of the heavy
quark is exchanged with that of a light quark. For the transposition
$(01)(2)$, the trace over the color matrices of the heavy quark and
of the first flavor is given by
\begin{align}
\label{eq:A7}
\mathrm{tr}_2(O_+X_1) =
\delta_{\alpha_1\beta_1}\,\mathrm{tr}_2\,O_+
+ i\eta^-_{k\alpha_1\beta_1}\mathrm{tr}_2(\tau^kO_+),
\end{align}
which contains the kernels $W_+$ and $W_{+,k}$. The rearrangement of
the color indices of the quark fields produces the generators
$\lambda^a/2$ at leading order in $1/N_c$, so that the contribution
of this permutation is given by
\begin{align}
\label{eq:A8}
(01)(2)
\quad\longrightarrow\quad
J_{+,22}
\left[
J^a_{+,11}\,
h^\dagger W_+\frac{\lambda^a}{2}h
+
\frac14J^a_{+,\mu\nu;11}h^\dagger W_{+,k}\frac{\lambda^a}{2}h
\,i\eta^-_{k\mu\nu}
\right].
\end{align}
The transposition $(02)(1)$ gives the same expression with the flavor
indices $1$ and $2$ interchanged. The two cycles of length three
produce the terms that are off-diagonal in flavor, one of which is
given by
\begin{align}
\label{eq:A9}
(021)
\quad\longrightarrow\quad
- J_{+,12}
\left[
J^a_{+,21}\,
h^\dagger W_+\frac{\lambda^a}{2}h
+
\frac14J^a_{+,\mu\nu;21}h^\dagger W_{+,k}\frac{\lambda^a}{2}h
\,i\eta^-_{k\mu\nu}
\right].
\end{align}
Collecting the six permutations, we obtain the interaction for
$N_f=2$ as
\begin{align}
S_{\mathrm{int},+}^{(2+1)}[\lambda_+]
={}&
\frac{i\lambda_+}{N_c}
\int d^4z\,
\Bigg\{
\det\, iJ_+(z)
\int d^4x\,d^4y\,
h^\dagger(x)W_+(x,y,z)h(y)
\nonumber\\
&+
\sum_{f,g=1}^{2}(-1)^{f+g}
\det{}'_{fg}iJ_+(z)\,
iJ^a_{+,fg}(z)
\int d^4x\,d^4y\,
h^\dagger(x)W_+(x,y,z)
\frac{\lambda^a}{2}h(y)
\nonumber\\
&+
\frac14
\sum_{f,g=1}^{2}(-1)^{f+g}
\det{}'_{fg}iJ_+(z)\,
iJ^a_{+,\mu\nu;fg}(z)
\int d^4x\,d^4y\,
h^\dagger(x)W_{+,k}(x,y,z)
i\eta^-_{k\mu\nu}
\frac{\lambda^a}{2}h(y)
\Bigg\}.
\label{eq:A10}
\end{align}
The contribution of the antiinstanton is obtained by the replacement
$\{\gamma_+,w_+,\eta^-_{k\mu\nu}\}\to
\{\gamma_-,w_-,\eta^+_{k\mu\nu}\}$.

The same classification holds for an arbitrary $N_f$. The
permutations that leave the pair of the heavy quark unchanged produce
the determinant $\det iJ_\pm$. Those in which this pair belongs to a
cycle with light flavors produce a minor of the matrix $iJ_\pm$
multiplied by a current with the color generator. The cycles that
contain the pair of the heavy quark and one light flavor yield the
terms that are diagonal in flavor, and those with more light flavors
yield the off-diagonal ones. They are combined into the sums
\begin{align}
\label{eq:A11}
\sum_{f,g=1}^{N_f}(-1)^{f+g}
\det{}'_{fg}iJ_{\pm}\,
iJ^a_{\pm,fg},
\qquad
\sum_{f,g=1}^{N_f}(-1)^{f+g}
\det{}'_{fg}iJ_{\pm}\,
iJ^a_{{\pm},\mu\nu;fg},
\end{align}
which appear in Eq.~\eqref{eq:15} together with the term proportional
to $\det iJ_\pm$.

\section{Wilson line in the field of a single instanton and the
  operator kernels}
\label{app:2}
We consider an instanton or an antiinstanton with the center $z$ in
the canonical orientation and in the singular gauge. Its field is
given by
$A^a_{\pm,\mu}(x)=\eta^{\mp}_{a\mu\nu}(x-z)_\nu\,\phi(x-z)$ with
$\phi(x)=2\rho^2/[x^2(x^2+\rho^2)]$ and
$A_{\pm,\mu}=A^a_{\pm,\mu}\tau^a/2$, where the upper and lower signs
refer to the instanton and the antiinstanton, respectively. For a
heavy quark at rest at the position $\mathbf{x}$, we use the relative
position $\mathbf{r}=\mathbf{x}-\mathbf{z}$ with $r=|\mathbf{r}|$ and
$\hat{\mathbf{r}}=\mathbf{r}/r$, and denote by $t$ the time relative
to $z_4$. The time component of the field at the position of the
heavy quark is then given by
$A_{\pm,4}=\pm\hat{\mathbf{r}}\cdot\boldsymbol\tau\,
\dot\Omega(r,t)$, where the function $\Omega(r,t)$ and its derivative
$\dot\Omega$ with respect to $t$ are written
as~\cite{Diakonov:1989un}
\begin{align}
\Omega(r,t)=\arctan\frac{t}{r}
-\frac{r}{\sqrt{r^2+\rho^2}}\arctan\frac{t}{\sqrt{r^2+\rho^2}},
\qquad
\dot\Omega=\frac{r\rho^2}{(r^2+t^2)(r^2+\rho^2+t^2)},
\qquad
\Omega(r,\pm\infty)=\pm\frac{\Delta(r)}{2},
\label{eq:B1}
\end{align}
with $\Delta(r)=\pi\big(1-r/\sqrt{r^2+\rho^2}\big)$. Since the color
matrix $\sigma_\pm=\pm\hat{\mathbf{r}}\cdot\boldsymbol\tau$ of
$A_{\pm,4}$ satisfies $\sigma_\pm^2=1$ and does not depend on $t$,
the path ordering is trivial. The Wilson line
$\mathcal{U}_\pm(t,t')$ from the time $t'$ to $t$ is therefore a
rotation in color space about the direction $\hat{\mathbf{r}}$, which
is written as
\begin{align}
\mathcal{U}_\pm(t,t')
=\exp\big[i\sigma_\pm\big(\Omega(t)-\Omega(t')\big)\big],
\qquad
\mathcal{U}_\infty\equiv\mathcal{U}_\pm(\infty,-\infty)
=e^{\pm i\Delta(r)\,\hat{\mathbf{r}}\cdot\boldsymbol\tau}.
\label{eq:B2}
\end{align}
The angle $\Delta(r)$ of the total rotation approaches $\pi$ for
$r\to0$ and decreases as $\pi\rho^2/(2r^2)$ for $r\gg\rho$. The
rotation takes place within the time interval
$|t|\lesssim\max(r,\rho)$, because $\dot\Omega$ decreases as $t^{-4}$
at large $|t|$.

We first evaluate the kernels in Eq.~\eqref{eq:13} at zero frequency
of the heavy quark, that is, integrated over the times $x_4$ and
$y_4$. The matrix element of the operator
$\partial_4(w_\pm-\partial_4^{-1})\partial_4$ between the times $t$
and $t'$ is given by
$-\partial_{t}\partial_{t'}[\theta(t-t')
(\mathcal{U}_\pm(t,t')-1)]$. Its integral over both times is equal to
the boundary value $\mathcal{U}_\infty-1$, so that the traces in
Eq.~\eqref{eq:13} without and with $\tau_k$ are obtained as
\begin{align}
\overline W_\pm
=\mathrm{tr}_2\big(\mathcal{U}_\infty-1\big)=-2(1-\cos\Delta),
\qquad
\overline W_{\pm,k}
=\mathrm{tr}_2\big(\tau_k(\mathcal{U}_\infty-1)\big)
=\pm2i\,\hat r_k\sin\Delta ,
\label{eq:B3}
\end{align}
where the bars indicate the integration over the times.

We next evaluate the kernels of the effective operator in
Eq.~\eqref{eq:59}. The relations $\partial_4w=1+iA_4w$ and
$w\partial_4=1+w\,iA_4$ together with Eq.~\eqref{eq:B2} give the two
matrix elements in Eq.~\eqref{eq:59} as
$\langle u_4|\partial_4w^{(0)}_\pm|x_4\rangle=l_0+l_1\sigma_\pm$ and
$\langle x_4|w^{(0)}_\pm\partial_4|u_4'\rangle=r_0+r_1\sigma_\pm$,
where the coefficients are defined as
\begin{align}
l_0&=\delta(u_4-x_4)-\theta(u_4-x_4)\,\dot\Omega(u_4)\sin\varphi_L,
&
l_1&=i\,\theta(u_4-x_4)\,\dot\Omega(u_4)\cos\varphi_L,
&
\varphi_L&=\Omega(u_4)-\Omega(x_4),
\nonumber\\
r_0&=\delta(x_4-u_4')
-\theta(x_4-u_4')\,\dot\Omega(u_4')\sin\varphi_R,
&
r_1&=i\,\theta(x_4-u_4')\,\dot\Omega(u_4')\cos\varphi_R,
&
\varphi_R&=\Omega(x_4)-\Omega(u_4'),
\label{eq:B4}
\end{align}
and $\Omega(u_4)$ stands for $\Omega(r,u_4-z_4)$. They are the same
for the instanton and the antiinstanton. We decompose the functional
in the canonical orientation as
$\mathcal{F}^{(0)}_\pm=\mathfrak{f}^b_\pm\,\tau^b/2
+\mathfrak{s}_\pm\mathbf{1}_2$ into its triplet part
$\mathfrak{f}^b_\pm$ and its singlet part $\mathfrak{s}_\pm$ with
respect to the $\mathrm{SU}(2)$ subgroup. Using the identities
$\mathrm{tr}_2(\tau_k\tau^b)=2\delta_{kb}$,
$\mathrm{tr}_2(\tau_k\tau^b\tau^m)=2i\varepsilon_{kbm}$, and
$\nu\tau^b\nu=2\hat r^b\nu-\tau^b$ with
$\nu=\hat{\mathbf{r}}\cdot\boldsymbol\tau$, we obtain the traces in
Eq.~\eqref{eq:59} apart from the factors $\delta^{(3)}$ as
\begin{align}
W^{\mathcal{F}}_\pm
&=\pm(\hat{\mathbf{r}}\!\cdot\!\boldsymbol{\mathfrak{f}}_\pm)\,
(l_0r_1+l_1r_0)+2\,\mathfrak{s}_\pm\,(l_0r_0+l_1r_1),
\nonumber\\
W^{\mathcal{F}}_{\pm,k}
&=\mathfrak{f}^k_\pm\,(l_0r_0-l_1r_1)
+2\hat r_k\,(\hat{\mathbf{r}}\!\cdot\!\boldsymbol{\mathfrak{f}}_\pm)\,
l_1r_1
\pm i\,\varepsilon_{kbm}\,\mathfrak{f}^b_\pm\,\hat r_m\,
(l_0r_1-l_1r_0)
\pm2\,\mathfrak{s}_\pm\,\hat r_k\,(l_0r_1+l_1r_0),
\label{eq:B5}
\end{align}
where $\varepsilon_{kbm}$ denotes the Levi-Civita symbol in three
dimensions. The coefficients $l_0$ and $r_0$ consist of a $\delta$
function and a term that describes the scattering of the heavy quark.
The product of the two $\delta$ functions corresponds to the first
term of Eq.~\eqref{eq:56}, the products with one $\delta$ function to
its second and third terms, and those without a $\delta$ function to
its fourth term. The integrals of the two matrix elements over the
times $u_4$ and $u_4'$ are given by
$\exp[i\sigma_\pm(\Delta/2-\Omega(x_4))]$ and
$\exp[i\sigma_\pm(\Delta/2+\Omega(x_4))]$, respectively, in agreement
with Eq.~\eqref{eq:57}. The operator $\mathcal{O}_{\mathcal{F}}$
therefore affects the kernels only by the parts $\mathfrak{f}^b_\pm$
and $\mathfrak{s}_\pm$ of the functional and by the matrix $\Gamma$.

The matrix $\mathbb{A}_\pm$ in Eq.~\eqref{eq:63} converts these
traces into a matrix that acts on the Dirac index of the light quark.
At zero frequency of the heavy quark, the instanton and the
antiinstanton in the canonical orientation act on its color by the
$2\times2$ matrices $X_\pm=x_0^{(\pm)}+x_m^{(\pm)}\tau_m$. We
decompose each coefficient as
$x^{(\pm)}=x^{\mathrm{e}}\pm x^{\mathrm{o}}$ into the parts that are
even and odd under the exchange of the instanton and the
antiinstanton. Summed over both, Eq.~\eqref{eq:63} then assigns to
$X_\pm$ the matrix
\begin{align}
\mathfrak{M}[X]=2x_0^{\mathrm{e}}+2x_0^{\mathrm{o}}\gamma_5
-2x_m^{\mathrm{e}}\Sigma_m+2x_m^{\mathrm{o}}\alpha^m ,
\qquad
\mathfrak{M}[\pm X_\pm]=\gamma_5\mathfrak{M}[X_\pm].
\label{eq:B6}
\end{align}
The even and odd singlet parts act on the light quark as a scalar and
a pseudoscalar, respectively, whereas the triplet parts couple the
direction of the color rotation to the spin of the light quark. For
the kernel $\mathbb{W}$, the matrices are given by
$X_\pm=\mathcal{U}_\infty-1$, and Eqs.~\eqref{eq:B2} and
\eqref{eq:B6} yield its light-quark matrix as
\begin{align}
\mathcal{V}(\mathbf{r})
=2\left(e^{i\Delta(r)\,\boldsymbol\alpha\cdot\hat{\mathbf{r}}}
-1\right),
\label{eq:B7}
\end{align}
where $\mathbf{r}$ denotes the position of the heavy quark relative
to the center of the instanton or antiinstanton, at which the
light-quark fields are taken.

We finally derive the chromomagnetic kernel at zero frequency of the
heavy quark. Equation~\eqref{eq:57} shows that the vertex of
$O_{\mathrm{mag}}$ integrated over the times is proportional to
$\Sigma_k\int dt\,\mathcal{U}(\infty,t)B_k(t)\,
\mathcal{U}(t,-\infty)$. Two properties of the instanton field relate
this integral to the Wilson line $\mathcal{U}_\infty$. First, the
field strength is self-dual for the instanton and anti-self-dual for
the antiinstanton, so that $B_{k,\pm}=\pm G_{k4,\pm}$. Second, the
chromoelectric field integrated along the path of the heavy quark
with the Wilson line is given by the derivative of
$\mathcal{U}_\infty$ with respect to the position of the heavy quark
as
\begin{align}
\int dt\,\mathcal{U}(\infty,t)\,G_{k4}(t)\,\mathcal{U}(t,-\infty)
=-i\,\partial_k\mathcal{U}_\infty ,
\label{eq:B8}
\end{align}
where $\partial_k$ acts on $\mathbf{r}$ at a fixed center. The
derivative of $\mathcal{U}_\infty$ with respect to $\varepsilon$
under the replacement of $A_4$ by $A_4-i\varepsilon\Sigma_kB_k$ is
therefore obtained as
\begin{align}
\partial_\varepsilon\mathcal{U}_\infty
=\Sigma_k\otimes\left(\mp i\,\partial_k\mathcal{U}_\infty\right)
=\Sigma_k\otimes\left[\pm i\,\Delta'\sin\Delta\,\hat r_k
+\partial_k\big(\sin\Delta\,\hat r_m\big)\tau_m\right].
\label{eq:B9}
\end{align}
The singlet part of Eq.~\eqref{eq:B9} has opposite signs for the
instanton and the antiinstanton and is proportional to $\hat r_k$, so
that it vanishes when the center is integrated over. Using the
relations $\mathfrak{M}[\pm X_\pm]=\gamma_5\mathfrak{M}[X_\pm]$ and
$\mathfrak{M}[\mathcal{U}_\infty-1]=\mathcal{V}$, we obtain the
light-quark matrix of the chromomagnetic kernel from
Eq.~\eqref{eq:B9} as
\begin{align}
\mathbb{W}^{\mathrm{mag}}\;\to\;
\Sigma^h_k\otimes\mathcal{V}^{(k)}(\mathbf{r}),
\qquad
\mathcal{V}^{(k)}=-i\,\gamma_5\,\partial_k\mathcal{V}
=2i\,\Delta'\sin\Delta\,\hat r_k\,\gamma_5
-2\left[\Delta'\cos\Delta\,\hat r_k\hat r_l
+\frac{\sin\Delta}{r}\left(\delta_{kl}-\hat r_k\hat r_l\right)
\right]\Sigma_l ,
\label{eq:B10}
\end{align}
where $\Sigma^h_k$ acts on the spin of the heavy quark and
$\mathcal{V}^{(k)}$ on the Dirac index of the light quark. The matrix
$\mathcal{V}^{(k)}$ is finite at $r\to0$ and decreases as $r^{-3}$ at
large $r$. In momentum space, the chromomagnetic kernel is given by
$\Sigma^h_k\otimes q_k\,\widetilde{\mathcal{V}}(\mathbf{q})\gamma_5$,
where $\widetilde{\mathcal{V}}(\mathbf{q})=\int d^3r\,
e^{-i\mathbf{q}\cdot\mathbf{r}}\mathcal{V}(\mathbf{r})$.

\section{Partial-wave form of the correlation functions}
\label{app:3}
We evaluate Eqs.~\eqref{eq:CX} and \eqref{eq:71} for $U=1$ in momentum
space. For the members of the doublets with $J=0$, the amplitude is
expanded in the components with $\ell=0$ and $1$ in
Eq.~\eqref{eq:52}, so that the ladder becomes a two-component integral
equation in the relative momentum $p$ and the energy $q_4$ of the
heavy quark. The loop of the light and heavy quarks acts on the
amplitude by the multiplication with
\begin{align}
\frac{F^2(K)\,\mathcal{P}_\chi(K)}{q_4-i0}
=I_s+I_4\gamma_4+I_v\,\boldsymbol\gamma\cdot\hat{\mathbf{p}},
\qquad K=(\mathbf{p},q_4-P_4),
\label{eq:C1}
\end{align}
where $\mathcal{P}_\chi(K)$ denotes the propagator of the light quarks
with the action in Eq.~\eqref{eq:34} at $U=1$, and the energies are
measured from $m_Q+\Delta M_Q$. Projected on the two components, the
loop is represented by
\begin{align}
\mathcal{N}^X=
\begin{pmatrix}
I_s\mp I_4&-iI_v\\
iI_v&I_s\pm I_4
\end{pmatrix},
\label{eq:C2}
\end{align}
where the upper and lower signs refer to the doublets $(0^-,1^-)$ and
$(0^+,1^+)$, respectively. The kernel $\mathbb{W}$ is represented by
its partial waves
\begin{align}
W^X_{ab}(k,p;k_4,q_4)
=4\pi\int_0^\infty dr\,r^2\,j_a(kr)\,j_b(pr)\,V^X_{ab}(k_4,q_4;r),
\qquad
V^X_{00}=V^X_{11}=V_0,
\quad
V^X_{01}=-V^X_{10}=\sigma_XV_t,
\label{eq:C3}
\end{align}
where $j_a$ denotes the spherical Bessel function, $\sigma_X=-1$ and
$+1$ are the intrinsic parities of the components with $\ell=0$ for
the doublets $(0^-,1^-)$ and $(0^+,1^+)$, respectively, and $k_4$ and
$q_4$ stand for the outgoing and incoming energies of the heavy quark.
With the full dependence on these energies, the potentials are given
by
\begin{align}
V_0={}&-2\int\!\!\int_{t>t'}dt\,dt'\,
e^{-ik_4t+iq_4t'}\,\dot\Omega(r,t)\,\dot\Omega(r,t')
\cos\big[\Omega(r,t)-\Omega(r,t')\big],
\nonumber\\
V_t={}&-2\int\!\!\int_{t>t'}dt\,dt'\,
e^{-ik_4t+iq_4t'}\,\dot\Omega(r,t)\,\dot\Omega(r,t')
\sin\big[\Omega(r,t)-\Omega(r,t')\big]
+2\int dt\,e^{-i(k_4-q_4)t}\,\dot\Omega(r,t),
\label{eq:C4}
\end{align}
with the function $\Omega$ in Eq.~\eqref{eq:B1}. The single integral
in $V_t$ arises from equal times $t=t'$ of the two interactions with
the field. At zero frequency, $k_4=q_4=0$, the potentials reduce to
$V_0=-2(1-\cos\Delta)$ and $V_t=2\sin\Delta$, which are the
radial projections of the traces in Eq.~\eqref{eq:B3}. With this static kernel, the energy of the heavy
quark enters only the loop in Eq.~\eqref{eq:C1}.

The chromomagnetic kernel in Eq.~\eqref{eq:B10} is used at zero
frequency of the heavy quark, and its dependence on the frequency is
not included. Its partial waves are given by Eq.~\eqref{eq:C3} with
\begin{align}
V^{\mathrm{mag}}_{00}=-\frac{2}{3r^2}\frac{d}{dr}\big(r^2\sin\Delta\big),
\qquad
V^{\mathrm{mag}}_{11}=-\frac{2r^2}{3}\frac{d}{dr}\Big(\frac{\sin\Delta}{r^2}\Big),
\qquad
V^{\mathrm{mag}}_{01}=-V^{\mathrm{mag}}_{10}=-\frac23\,\sigma_X\,\Delta'\sin\Delta,
\label{eq:C5}
\end{align}
where the factor $d_H$ is divided out. After the traces over the
color and Dirac indices, the product $g_0\mathbb{W}\Pi$ is represented
by $(M/2)W^X\mathcal{N}^X$, and Eq.~\eqref{eq:71} is written as
\begin{align}
G_X(P_4;\varepsilon)\propto
\bar{\mathbf{s}}^T\mathcal{N}^X
\Big[1-\frac M2\big(W^X+\varepsilon\,d_HW^{\mathrm{mag}}\big)
\mathcal{N}^X\Big]^{-1}\mathbf{s},
\qquad
\bar{\mathbf{s}}=\eta\,\mathbf{s},
\quad
\eta=\mathrm{diag}(1,-1),
\label{eq:C6}
\end{align}
where the products contain the measure
$\int p^2dp/(2\pi^2)\int dq_4/(2\pi)$, and the proportionality
constant cancels in Eq.~\eqref{eq:72} and in $m_{\mathrm{eff}}(\tau)$.
For $\varepsilon=0$, Eq.~\eqref{eq:C6} gives Eq.~\eqref{eq:CX}. The
local currents have $\mathbf{s}=(1,0)$, and the correlation function
$C(\tau)$ is obtained from Eq.~\eqref{eq:C6} by the
Fourier transform in Eq.~\eqref{eq:CX}.

\bibliography{Refs}
\end{document}